\documentclass[final,journal]{IEEEtran}
\usepackage{amsmath,amssymb,amsfonts,bm}
\usepackage{graphicx}
\usepackage{cite}
\usepackage{booktabs}
\usepackage{array}
\usepackage[nolist]{acronym}
\usepackage{algorithm}
\usepackage{algorithmic}
\usepackage{tikz}
\usetikzlibrary{arrows.meta,positioning,fit}
\newcommand{\E}{\mathbb{E}}

\newcommand{\Lcal}{\mathcal{L}}

\newcommand{\NL}{N_{\mathrm{L}}}
\newcommand{\NF}{N_{\mathrm{F}}}
\newcommand{\NU}{N_{\mathrm{U}}}
\newcommand{\Btot}{B_{\mathrm{tot}}}
\newcommand{\Bcl}{B_{\mathrm{cl}}}
\newcommand{\ind}{\mathbf{1}}
\newcommand{\Ivec}{\bm{I}}

\newcommand{\dd}{\mathrm{d}}

\newcommand{\Rset}{\mathcal{R}}
\newcommand{\Uset}{\mathcal{U}}

\newtheorem{definition}{Definition}
\newtheorem{lemma}{Lemma}
\newtheorem{theorem}{Theorem}
\newtheorem{proposition}{Proposition}
\newtheorem{corollary}{Corollary}
\newtheorem{remark}{Remark}

\acrodef{LEO}{low-Earth-orbit}
\acrodef{BPP}{binomial point process}
\acrodef{SG}{stochastic geometry}
\acrodef{RB}{resource block}
\acrodef{DF}{decode-and-forward}
\acrodef{ISL}{inter-satellite link}
\acrodef{LU}{leader--user}
\acrodef{FU}{follower--user}
\acrodef{LF}{leader--follower}
\acrodef{SINR}{signal-to-interference-plus-noise ratio}
\acrodef{SNR}{signal-to-noise ratio}
\acrodef{SR}{shadowed--Rician}
\acrodef{CDF}{cumulative distribution function}
\acrodef{CCDF}{complementary cumulative distribution function}
\acrodef{LT}{Laplace transform}
\acrodef{MC}{Monte Carlo}
\acrodef{CI}{confidence interval}
\acrodef{TLE}{two-line element}
\acrodef{SGP4}{Simplified General Perturbations 4}
\acrodef{UE}{user equipment}
\acrodef{UPA}{uniform planar array}
\acrodef{OFDMA}{orthogonal frequency-division multiple access}
\acrodef{PF}{proportional fairness}
\acrodef{RSRP}{reference signal received power}
\acrodef{CVaR}{conditional value-at-risk}
\acrodef{KKT}{Karush--Kuhn--Tucker}

\begin{document}

\title{Load-Aware Multiuser Beam Steering and Resource Allocation for Follower-Based Low Earth Orbit Satellite Networks}

\author{ Rundong Li, Peng Wu, Lu Feng, and Peidong Zhu, {\em Senior Member, IEEE} \thanks{This paper was supported by the Aid Program for Science and Technology Innovative Research Team in Higher Educational Institutions of Hunan Province, the Key Research and Development Projects of Hunan Provincial Department of Science and Technology (2024JK2062, 2025JK2058), and the National Natural Science Foundation of China (42471384).
\par
The authors are with School of Electronic Information and Electrical Engineering, Changsha University, Changsha 410022, China. Corresponding author: Peng Wu. (e-mail: lirundong@stu.ccsu.edu.cn; wupeng@ccsu.edu.cn; fenglu@ccsu.edu.cn; zpd@ccsu.edu.cn).
\par
This work has been submitted to the IEEE for possible publication. Copyright may be transferred without notice, after which this version may no longer be accessible.
}
\vspace{-6mm}
}
\maketitle
\setlength{\abovedisplayskip}{1.1ex plus 3pt minus 2pt}
\setlength{\belowdisplayskip}{1.1ex plus 3pt minus 2pt}
\setlength{\abovedisplayshortskip}{0pt plus 3pt}
\setlength{\belowdisplayshortskip}{1.1ex plus 3pt minus 2pt}
\setlength{\jot}{1.5pt}
\setlength{\floatsep}{4pt plus 1pt minus 1pt}
\setlength{\textfloatsep}{6pt plus 1pt minus 2pt}
\setlength{\intextsep}{4pt plus 1pt minus 1pt}
\setlength{\dblfloatsep}{4pt plus 1pt minus 1pt}
\setlength{\dbltextfloatsep}{6pt plus 1pt minus 2pt}
\setlength{\abovecaptionskip}{2pt}

\begin{abstract}
Satellite communication networks constitute a vital component of 6G networks and can be applied to vehicular networks. In a follower-based Low Earth Orbit (LEO) satellite cluster, service performance can be enhanced by utilizing neighboring satellites as parallel transmission branches. In practical scenarios, however, resources are finite, and the gains derived from follower satellites depend on user load. Furthermore, multi-user beams alter co-channel interference experienced by other clusters, thereby impacting overall performance. We model leader locations by a spherical binomial point process and derive a joint interference transform for scheduled beams. The transform retains the common reuse state of every external cluster and yields end-to-end coverage and long-term rate with leader--follower forwarding. We then formulate a weighted proportional-fair problem under scheduled-user coverage and cluster resource constraints. Hungarian matching assigns users to active branches. A conditional value-at-risk-constrained convex program allocates bandwidth and power, and utility-improving add/drop moves update follower activity. Numerical results show  that he algorithm reaches the exhaustive-search optima in all tested small cases. Adaptive steering preserves the gain of large arrays over a wide user region, whereas narrow fixed beams suffer severe off-axis loss. At high load, proportional-fair scheduling more than triples the fifth-percentile rate with little reduction in mean rate. The useful follower population increases with load because additional branches are occupied more often. The results also show that interference reduction from a larger reuse factor may not offset the accompanying bandwidth loss. Orbital propagation confirms that adaptive steering remains effective as satellite visibility and user association change. These results provide a practical reference for satellite cluster communication.
\end{abstract}


\section{Introduction}
\subsection{Motivation}
Low-Earth orbit (LEO) satellite networks provide wide-area access for mobile wireless systems as orbital motion changes satellite visibility and user association. New Radio non-terrestrial network specifications provide a fifth-generation access framework for such services \cite{3gpp38300,alhraishawi2023ngso}. Compared with geostationary systems, LEO constellations can reduce propagation delay and path loss \cite{xiao2022leo,lagunas2024leoConnectivity}. They also support closer integration with terrestrial networks and onboard processing \cite{kodheli2021newspace}. As constellation density and user load increase, the interference experienced by a ground user depends strongly on its serving-satellite selection \cite{kim2025coexistence}. Thus, the useful contribution of an additional satellite depends on the users it serves and the resources it consumes.

Stochastic geometry (SG) provides an analytical framework for these effects \cite{wang2025sphericalSG}. A spherical binomial point process (BPP) preserves finite Earth--orbit geometry in coverage and rate analysis \cite{okati2020downlink}. Nonhomogeneous SG captures the latitude-dependent density of inclined constellations \cite{okati2022nonhomogeneous}. Shadowed--Rician (SR) fading describes satellite--ground link fluctuations \cite{jung2022shadowed,kim2024multiBeamSR}. In a leader--follower cluster, a capable leader is accompanied by nearby followers \cite{ru2026follower}. We retain this cluster geometry and account for associated users, steered beams, and shared resources.

Under a fixed cluster budget, follower activation increases the number of users that can be served concurrently. It also divides the available resources among more branches. Each follower requires a decodable leader--follower (LF) link and can add interference to reused clusters. Common cluster states further correlate interference across scheduled links \cite{zhong2025correlation}. We therefore study how user load and beam alignment determine the useful number of active followers.

\subsection{Related Works}
Three lines of research inform the present problem. First, spherical BPP models characterize coverage and average rate in finite LEO constellations \cite{okati2020downlink,talgat2021sgleo}. Their nonhomogeneous extension accounts for inclination-dependent density and interference \cite{okati2022nonhomogeneous}. Satellite--ground fading has been studied through SR outage analysis \cite{jung2022shadowed} and multi-beam interference distributions \cite{kim2024multiBeamSR}. Conditional contact angles also capture the coupled visibility and serving geometry of relayed LEO links \cite{wang2022conditionalAngle}. We retain these geometric and fading models and extend the interference marks to scheduled beams.

Second, dense satellite networks experience interference that depends on simultaneous transmissions \cite{jia2021uplink,dwivedi2023performance}. Joint beamforming and user scheduling address this coupling in cooperative networks \cite{zhang2024multiSatCoop}. Flexible payloads allocate resources according to spatially uneven demand \cite{bhandari2024flexibleResource}. Recent beam-hopping work also adapts beam patterns and power to traffic demand \cite{zhang2026beamPattern}. Under non-orthogonal multiple access, user ordering changes coverage and spectral efficiency \cite{li2026nomaLEO}. Our orthogonal frequency-division multiple access (OFDMA) model coordinates one scheduled user per branch with cluster-level reuse. Lower-tail service remains relevant because average coverage does not describe the variation across users \cite{sun2023finegrainedLEO}.

Third, clustering provides an architectural basis for cooperative LEO service \cite{jung2023satelliteClustering}. Cluster geometry and inter-satellite interference affect outage and coverage \cite{jung2023satellite,lee2025clustered}. The follower-based model in \cite{ru2026follower} establishes the single-user geometric baseline. We use that geometry to analyze scheduled multiuser downlinks in reused clusters.

Resource blocks (RBs) of a reused cluster share the same frequency-plan state. Their interference powers are consequently dependent. At the same time, each active follower uses part of the cluster budget and relies on LF decoding. We analyze this dependence and allocate the available branches according to associated-user load.

\subsection{Contribution}

This paper addresses that gap through the following contributions:

\begin{itemize}

\item We develop a multiuser access model for follower-based LEO clusters. User equipment (UEs) associate by long-term reference signal received power (RSRP). OFDMA allows each active branch to serve one UE per slot with a user-directed uniform planar array (UPA) beam. The cluster shares a fixed ground-access budget, while follower service remains limited by LF forwarding.

\item We derive a joint interference transform for scheduled beams under cluster-level reuse. Its derivatives give conditional interference moments and joint coverage across scheduled links. They also quantify cross-RB covariance caused by common reuse. The rate analysis retains the LF bottleneck.

\item We develop a weighted proportional-fair (PF) scheduler that combines Hungarian matching with conditional value-at-risk (CVaR) constrained resource allocation. Follower activation is accepted only when it increases utility. If no candidate update is accepted, the final assignment is exchange-stable within the prescribed tolerance. Under Slater's condition, the continuous allocation satisfies the Karush--Kuhn--Tucker (KKT) conditions.

\item We examine how user load and frequency reuse change the value of follower activation. Small-scale exhaustive search provides a benchmark for the allocation algorithm. Orbital propagation from two-line element (TLE) data examines adaptive steering as visibility and association change.

\end{itemize}

\section{System Model}\label{sec: sys mod}
\begin{figure*}[!ht]
\centering
\includegraphics[width=0.9\linewidth]{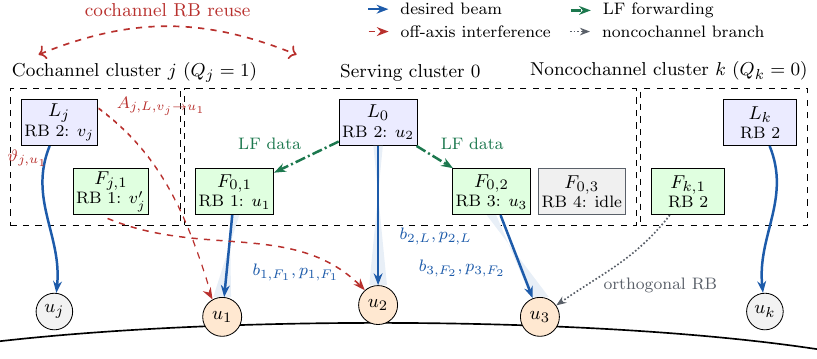}
\caption{Multiuser follower-based LEO downlink.}
\label{fig:system-model}
\end{figure*}

We consider the multiuser follower-based LEO downlink shown in Fig.~\ref{fig:system-model}. Each cluster comprises one leader, its followers, and an associated UE set. The serving cluster schedules mutually orthogonal ground links, while external clusters may reuse the same RBs. Table~\ref{tab:simulation-parameters} summarizes the main notation and parameter values.

\begin{table*}[!ht]
\caption{System parameters and values considered~\cite{okati2020downlink,jung2023satelliteClustering,ru2026follower,talgat2024maximizing}.}
\label{tab:simulation-parameters}
\centering
\renewcommand{\arraystretch}{1.00}
\begin{tabular}{|c|c|c|c|}
\hline
Notation & Parameter & Values used & Values considered\\ \hline \hline

$R_{\oplus},h$ & Earth radius and satellite altitude
& $6371\,\mathrm{km}$, $600\,\mathrm{km}$ & $h=500{:}1200\,\mathrm{km}$\\ \hline
$\NL$ & Number of leader clusters
& $1000$ & $\NL=300{:}1800$\\ \hline
$\NF$ & Number of available followers per leader cluster
& $10$ &$\NF\in\{0,2,4,6,8,10\}$\\ \hline
$\NU,\rho$ & Number of associated UEs and normalized load
& $12$, $1$ & $\rho\in\{0.5,1,2,4\}$\\ \hline
$\theta_{\mathrm{c}},\theta_{\max}$ & Follower-cap and maximum visible angles
& $1^\circ,45^\circ$ & $\theta_{\mathrm{c}}\in[0.2^\circ,3^\circ]$\\ \hline
$\Btot,K$ & Total ground bandwidth and reuse factor
& $100\,\mathrm{MHz}$, $3$ & $K\in\{1,3,6\}$\\ \hline
$p_{\mathrm{av}}$ & Physical follower availability
& $1$ & $p_{\mathrm{av}}\in\{0.8,1\}$\\ \hline
$\gamma_{\mathrm A},\gamma_{\mathrm{LF}}$ & Access and LF decoding thresholds
& $-5$, $-5\,\mathrm{dB}$ & $\gamma\in[-25,20]\,\mathrm{dB}$\\ \hline
$P_{\mathrm{L}}^{(0)},P_{\mathrm{F}}^{(0)},P_{\mathrm{LF}}$
& Leader-access, follower-access, and LF transmit powers
& $20,15,5\,\mathrm{dBW}$ & Not varied\\ \hline
$P_{\mathrm{cl}},P_r^{\max}$ & Cluster-total power and branch limit
& $20\,\mathrm{dBW}$, $40\,\mathrm{W}$ & Not varied\\ \hline
$M_x,M_y$ & UPA dimensions
& $4,4$ & $1\!\times\!1$, $4\!\times\!4$, $8\!\times\!8$\\ \hline
$G_0,G_{\mathrm{LF}}$ & Deterministic access and LF gains
& $30,30\,\mathrm{dBi}$ & Not varied\\ \hline
$g_{\mathrm{I}}$ & Fixed-beam reference coupling
& $-20\,\mathrm{dB}$ & Fixed-beam comparison\\ \hline
$\lambda_{\mathrm{L}},\lambda_{\mathrm{F}},\lambda_{\mathrm{LF}}$
& Link wavelengths & $0.015,0.015,0.015\,\mathrm{m}$ & Not varied\\ \hline
$\zeta_{\mathrm{U}},\zeta_{\mathrm{F}},N_{0,\mathrm U},N_{0,\mathrm F}$
& Attenuation and noise spectral densities
& $-2$, $0\,\mathrm{dB}$, $-167$, $-167\,\mathrm{dBm/Hz}$ & Not varied\\ \hline
$(\eta_{\mathrm c},\alpha,S)$ & Coverage target, CVaR level, and sample count
& $(0.8,0.8,20)$ & Not varied\\ \hline
$b_{\min}$ & Minimum bandwidth of a scheduled branch
& $0.05\,\mathrm{MHz}$ & Not varied\\ \hline
$(\Omega,b_{\mathrm s},m)$ & Shadowed--Rician parameters
& $(1.29,0.158,19.4)$ & Not varied\\ \hline

\end{tabular}
\end{table*}

\subsection{Spatial and Association Model}
Following the spherical BPP abstraction for LEO downlinks \cite{okati2020downlink}, we model the $\NL$ leaders as a homogeneous BPP on the sphere of radius $R_{\mathrm{S}}=R_{\oplus}+h$, where $R_{\oplus}$ and $h$ are the Earth radius and satellite altitude. UE locations form an independent finite point process on the Earth. Section~V considers uniform and two-hotspot user distributions. For the conditional link analysis, a tagged scheduled UE is placed at the north pole without loss of generality, and $\Theta_j$ denotes its central angle to leader $j$.

\begin{definition}[Contact Angle] \label{def:contact-angle}
For the fixed network geometry considered in Section~II-A, the contact angle of a satellite is the central angle between the tagged UE and that satellite. The contact angle of leader $j$ is $\Theta_j$. A space--ground link is visible when its contact angle does not exceed $\theta_{\max}$. Provided that at least one leader is visible, the associated-leader contact angle is
\begin{equation}
\Theta_0=\min_{1\leq j\leq\NL}\Theta_j,
\label{eq:associated-leader-contact-angle}
\end{equation}
where $\Theta_0$ denotes the associated-leader contact angle, $\Theta_j$ denotes the tagged UE's contact angle to leader $j$, and $j\in\{1,\ldots,\NL\}$ indexes the $\NL$ leaders.
\end{definition}

Let $\Rset_j=\{\mathrm{L},(\mathrm{F},1),\ldots,(\mathrm{F},\NF)\}$ be the candidate service branches of cluster $j$. For UE $u$, let $\overline S_{j,u}$ be the strongest long-term RSRP among its visible branches in cluster $j$, including deterministic path loss and broadside reference gain but excluding fast fading and instantaneous scheduling. The system-level association is $J_u=\arg\max_j\overline S_{j,u}$, with ties resolved by a fixed index rule. Under equal leader reference gains, the analytical serving-leader kernel reduces to the nearest visible leader in Definition~\ref{def:contact-angle}.
\begin{definition}[Associated User Set] \label{def:associated-user-queue}
For a given network geometry and long-term RSRP values $\{\overline S_{j,u}\}$, the associated user set of cluster $j$ is $\Uset_j=\{u:J_u=j\}$. During each scheduling interval, $\Uset_j$ and the slowly varying geometry remain fixed, while scheduling activity and fast fading may change between slots. The tagged UE is selected from $\Uset_0$, its serving cluster is indexed by $0$, and the remaining leaders form the external-cluster index set $\mathcal{E}=\{1,\ldots,\NL-1\}$.
\end{definition}
Throughout the analysis, we condition on the tagged UE having at least one visible leader. The scheduler and the load-dependent interference marks use the associated user set in Definition~\ref{def:associated-user-queue}.

The Euclidean distance between the tagged UE and a satellite at central angle $\theta$ is
\begin{equation}
r_{\mathrm{U}}(\theta)=
\sqrt{R_{\oplus}^{2}+R_{\mathrm{S}}^{2}
-2R_{\oplus}R_{\mathrm{S}}\cos\theta},
\label{eq:ground-distance}
\end{equation}
where $r_{\mathrm U}(\theta)$ denotes the user--satellite distance at central angle $\theta$, and $R_{\oplus}$ and $R_{\mathrm S}$ are the Earth and orbital-sphere radii defined above.
Each leader has $\NF$ available followers. Consistent with the uniform follower-cluster model in \cite{ru2026follower}, the followers are independently and uniformly distributed in a spherical cap of angular radius $\theta_{\mathrm{c}}$ centered at their parent. Let $\Psi_{j,i}$ and $\Phi_{j,i}$ denote the polar offset and azimuth of follower $i$ relative to leader $j$, and let $f_{\Psi}(\psi)$ and $f_{\Phi}(\phi)$ denote their respective probability density functions (PDFs). These PDFs are
\begin{equation}
f_{\Psi}(\psi)=\frac{\sin\psi}{1-\cos\theta_{\mathrm{c}}},\quad
f_{\Phi}(\phi)=\frac{1}{2\pi},
\label{eq:cap-offset-pdf}
\end{equation}
Their supports are $0\leq\psi\leq\theta_{\mathrm{c}}$ and $0\leq\phi<2\pi$. By the spherical law of cosines, the central angle from follower $(j,i)$ to the user satisfies
\begin{equation}
\cos\Theta_{j,i}^{\mathrm{F}}
=\cos\Theta_j\cos\Psi_{j,i}
+\sin\Theta_j\sin\Psi_{j,i}\cos\Phi_{j,i},
\label{eq:follower-angle}
\end{equation}
where $\Theta_{j,i}^{\mathrm F}$ denotes the contact angle of follower $i$ in cluster $j$, and superscript $\mathrm F$ identifies a follower quantity. When the indices are omitted, $\Theta^{\mathrm{F}}(\theta,\psi,\phi)$ denotes the angle in \eqref{eq:follower-angle}. Visibility is determined by $\Theta_{j,i}^{\mathrm{F}}$, so a follower may be visible even when its parent leader lies outside the visible region. The leader--follower distance is
\begin{equation}
r_{\mathrm{LF}}(\psi)=2R_{\mathrm{S}}\sin(\psi/2),
\label{eq:isl-distance}
\end{equation}
where $r_{\mathrm{LF}}(\psi)$ denotes the leader--follower distance for polar offset $\psi$, and subscript $\mathrm{LF}$ denotes a leader--follower link.

Let $D_{j,i}\in\{0,1\}$ be the follower-availability mark, with $\Pr(D_{j,i}=1)=p_{\mathrm{av}}$. A follower with $D_{j,i}=0$ neither serves the user nor generates interference. Conditional on the parent locations, follower offsets are independent across followers and clusters. Availability marks, resource marks, and fading variables are mutually independent and independent of the geometry unless a shared cluster-level mark explicitly couples them.

\subsection{Resource, Channel, and Interference Model}
The fixed ground-link bandwidth $\Btot$ is divided among $K$ reuse colors, consistent with resource-managed LEO downlink designs \cite{bhandari2024flexibleResource}. Each cluster selects one color independently. The resulting bandwidth $\Bcl$ available to a cluster is
\begin{equation}
\Bcl=\frac{\Btot}{K}.
\label{eq:cluster-bandwidth}
\end{equation}
Within cluster $j$, the leader and followers form the branch set $\Rset_j$. For a candidate link from branch $r$ to UE $u$, define the visibility and availability indicator
\begin{equation}
\mathsf V_{j,r\rightarrow u}=\begin{cases}
\ind\{\Theta_{j\rightarrow u}\leq\theta_{\max}\},&r=\mathrm L,\\
D_{j,i}\ind\{\Theta_{j,i\rightarrow u}^{\mathrm F}\leq\theta_{\max}\},&r=(\mathrm F,i),
\end{cases}
\label{eq:branch-link-visibility}
\end{equation}
where $\ind\{\cdot\}$ is the indicator function, $\mathsf V_{j,r\rightarrow u}$ equals one when branch $r$ of cluster $j$ can transmit to UE $u$, and $\Theta_{j\rightarrow u}$ and $\Theta_{j,i\rightarrow u}^{\mathrm F}$ are the corresponding leader and follower contact angles. Let $z_{j,r}\in\{0,1\}$ indicate whether branch $r$ is active and let $x_{j,u,r}\in\{0,1\}$ indicate that branch $r$ serves UE $u\in\Uset_j$ in the current slot. The leader satisfies $z_{j,\mathrm{L}}=1$, while a follower satisfies $z_{j,(\mathrm{F},i)}\leq D_{j,i}$. The one-branch--one-UE OFDMA and link-feasibility constraints are
\begin{equation}
\sum_{u\in\Uset_j}x_{j,u,r}\leq z_{j,r},\qquad
\sum_{r\in\Rset_j}x_{j,u,r}\leq1,\qquad
x_{j,u,r}\leq\mathsf V_{j,r\rightarrow u}.
\label{eq:assignment-constraints}
\end{equation}
Let $b_{j,u,r}$ and $p_{j,u,r}$ be the allocated access bandwidth in hertz and transmit power in watts, and let $P_{\mathrm{cl}}$ be the cluster-total access-power budget. Under the fixed cluster-total resource convention used by the main model,
\begin{equation}
\scalebox{0.87}{$\displaystyle
\sum_{u\in\Uset_j}\sum_{r\in\Rset_j}x_{j,u,r}b_{j,u,r}\leq\Bcl,\qquad
\sum_{u\in\Uset_j}\sum_{r\in\Rset_j}x_{j,u,r}p_{j,u,r}\leq P_{\mathrm{cl}}.
$}
\label{eq:cluster-resource-constraints}
\end{equation}
The variables also satisfy $0\leq b_{j,u,r}\leq x_{j,u,r}\Bcl$ and $0\leq p_{j,u,r}\leq x_{j,u,r}P_r^{\max}$, where $P_r^{\max}$ is the branch power limit imposed by the payload amplifier. For comparison with earlier follower models, the fixed per-satellite (PS) scheme assigns powers $P_{\mathrm{L}}^{(0)}$ and $P_{\mathrm{F}}^{(0)}$ to the active leader and each active follower, respectively. Superscript $(0)$ identifies these fixed PS values, and the total access power is
\begin{equation}
P_{\mathrm{cl}}^{(\mathrm{PS})}
=P_{\mathrm{L}}^{(0)}+\sum_{i=1}^{\NF}z_{j,(\mathrm{F},i)}P_{\mathrm{F}}^{(0)},
\label{eq:per-satellite-power}
\end{equation}
where $P_{\mathrm{cl}}^{(\mathrm{PS})}$ denotes the total access power under the PS scheme. The summation includes only followers with $z_{j,(\mathrm F,i)}=1$.
The main analysis uses the fixed cluster-total resource convention, while the PS scheme provides a reference to earlier follower studies. The LF links use separately provisioned powers $P_{\mathrm{LF},i}$ and bandwidths $B_{\mathrm{LF},i}$ because they forward data and do not consume the ground-access budget.

Relative to the serving cluster, the common reuse-color matching mark of external cluster $j$ is $Q_j\sim\operatorname{Bernoulli}(1/K)$. Let $V_{j,r}$ be the UE scheduled by branch $r$ when that branch is active, and define the endogenous RB-activity mark
\begin{equation}
\varpi_{j,r}=z_{j,r}\sum_{v\in\Uset_j}x_{j,v,r}\in\{0,1\},
\label{eq:endogenous-activity}
\end{equation}
where $\varpi_{j,r}=1$ means that branch $r$ of cluster $j$ occupies the considered RB, and $v$ indexes the UEs in $\Uset_j$.
All RBs of an external cluster share $Q_j$, thereby preserving the dependence induced by cluster-level reuse. The activity $\varpi_{j,r}$ instead depends on the associated user set, matching decision, and follower activation. Let $\NU=|\Uset_0|$ and let $R_{\mathrm a}=|\Rset_{\mathrm a}|$ be the number of active branches. The normalized user load is $\rho=\NU/R_{\mathrm a}$. Independent Bernoulli activity, as used in the original single-user model, is considered only as a limiting reference case.

Every satellite carries an $M_x\times M_y$ half-wavelength UPA with $M=M_xM_y$ elements. Let $\bm q=[q_x,q_y]^{\mathsf T}$ contain the direction cosines of a ground link in the local satellite tangent frame. With element indices $m_x\in\{0,\ldots,M_x-1\}$ and $m_y\in\{0,\ldots,M_y-1\}$, the unit-norm array response is
\begin{equation}
\bm a(\bm q)=\frac{1}{\sqrt M}
\left[e^{\mathrm{i}\pi(m_xq_x+m_yq_y)}\right]_{m_x,m_y},
\label{eq:upa-response}
\end{equation}
where $\bm a(\bm q)$ denotes the unit-norm UPA response in direction $\bm q$, $[\cdot]_{m_x,m_y}$ stacks the responses over the two element indices, and $\mathrm{i}=\sqrt{-1}$. When the steering direction is quantized by a beam codebook $\mathcal Q(\cdot)$, branch $r$ serving UE $u$ uses $\bm w_{r,u}=\bm a(\mathcal Q(\bm q_{r,u}))$. The desired and off-axis array gains are
\begin{align}
A_{r,u}&=M\left|\bm a(\bm q_{r,u})^{\mathsf H}\bm w_{r,u}\right|^2,\label{eq:desired-array-gain}\\
A_{j,r,v\rightarrow u}&=M\left|\bm a(\bm q_{j,r\rightarrow u})^{\mathsf H}\bm w_{j,r,v}\right|^2,
\label{eq:interference-array-gain}
\end{align}
where $A_{r,u}$ denotes the desired gain from serving branch $r$ to UE $u$, and $A_{j,r,v\rightarrow u}$ denotes the gain from branch $(j,r)$ toward UE $u$ when its beam is steered toward scheduled UE $v$. Moreover, $\bm q_{j,r\rightarrow u}$ is the direction from the interfering branch to UE $u$, $\bm w_{j,r,v}$ is the interfering steering vector, and $(\cdot)^{\mathsf H}$ denotes conjugate transpose. Unquantized perfect steering gives $A_{r,u}=M$. The fixed-beam reference sets $\bm w_{r,u}=\bm a(\bm0)$ for every UE and uses the scalar coupling $g_{\mathrm I}$ for external interference, as in the original model.

Let $W$ denote a ground-link fading power with average line-of-sight power $\Omega>0$, diffuse scale $b_{\mathrm s}>0$ (so $2b_{\mathrm s}$ is the average diffuse power), and shadowing parameter $m>0$. Its cumulative distribution function (CDF) follows the follower-based link model in \cite{ru2026follower} and is
\begin{align}
F_W(w)
&=\left(\frac{2b_{\mathrm s}m}{2b_{\mathrm s}m+\Omega}\right)^m
\sum_{\kappa=0}^{\infty}\frac{(m)_{\kappa}}{\kappa!\Gamma(\kappa+1)}
\left(\frac{\Omega}{2b_{\mathrm s}m+\Omega}\right)^{\kappa} \notag\\
&\quad\times\gamma\left(\kappa+1,\frac{w}{2b_{\mathrm s}}\right),
\label{eq:sr-cdf}
\end{align}
where $F_W(w)$ denotes the CDF of SR fading power $W$ evaluated at $w\geq0$, $\kappa$ is a nonnegative integer mixture index, $(m)_{\kappa}$ is the Pochhammer symbol, and $\Gamma(\cdot)$ and $\gamma(\cdot,\cdot)$ are the Gamma function and lower incomplete Gamma function, respectively. Conditional on the satellite geometry, fading powers are independent across links. For tagged UE $u$ and serving branch $r\in\Rset_0$, let $d_{u,r}$ be the access distance obtained from \eqref{eq:ground-distance} using the contact angle of branch $r$. The desired channel power gain excluding transmit power is
\begin{equation}
H_{u,r}=G_0\zeta_{\mathrm U}A_{r,u}W_{u,r}
\left(\frac{\lambda_r}{4\pi d_{u,r}}\right)^2,
\label{eq:desired-channel-gain}
\end{equation}
where $H_{u,r}$ denotes the desired channel power gain of pair $(u,r)$ excluding transmit power, $W_{u,r}$ is its SR fading power, and $G_0$, $\zeta_{\mathrm U}$, and $\lambda_r$ are the reference element/link gain, space--ground attenuation, and branch wavelength, respectively. The aggregate cochannel interference on the RB assigned to pair $(u,r)$ is
\begin{equation}
\begin{split}
I_{u,r}=\sum_{j\in\mathcal E}Q_j\varpi_{j,r}\mathsf V_{j,r\rightarrow u}p_{j,V_{j,r},r}
G_0\zeta_{\mathrm U}A_{j,r,V_{j,r}\rightarrow u}W_{j,r\rightarrow u}\\[-1mm]
{}\times\left(\frac{\lambda_r}{4\pi d_{j,r\rightarrow u}}\right)^2,
\end{split}
\label{eq:scheduled-interference}
\end{equation}
where $I_{u,r}$ denotes the aggregate cochannel interference observed by pair $(u,r)$, and $p_{j,V_{j,r},r}$ is the power allocated by external branch $(j,r)$ to its scheduled UE $V_{j,r}$. Moreover, $d_{j,r\rightarrow u}$ is the distance from that branch to UE $u$, and $W_{j,r\rightarrow u}$ is the corresponding SR fading power. Availability is enforced through $z_{j,(\mathrm F,i)}\leq D_{j,i}$, whereas $\mathsf V_{j,r\rightarrow u}$ determines whether the interfering link reaches UE $u$. The components of $\Ivec_u=(I_{u,r}:r\in\Rset_0)$ share external parent locations, reuse marks $Q_j$, scheduling states, and beam directions and are therefore correlated. Orthogonal access RBs eliminate intra-cluster ground-link interference.

Let $N_{0,\mathrm U}$ be the one-sided user-receiver thermal-noise power spectral density. Conditioned on $x_{0,u,r}=1$, the instantaneous access signal-to-interference-plus-noise ratio (SINR) and access rate are
\begin{equation}
\Gamma_{u,r}^{\mathrm A}=\frac{p_{0,u,r}H_{u,r}}{b_{0,u,r}N_{0,\mathrm U}+I_{u,r}},\qquad
C_{u,r}^{\mathrm A}=b_{0,u,r}\log_2(1+\Gamma_{u,r}^{\mathrm A}),
\label{eq:scheduled-access-link}
\end{equation}
where $\Gamma_{u,r}^{\mathrm A}$ and $C_{u,r}^{\mathrm A}$ denote the instantaneous access-link SINR and rate, respectively, and superscript $\mathrm A$ labels an access-link quantity.
Let $N_{0,\mathrm F}$ denote the follower-receiver noise power spectral density. With inter-satellite link (ISL) fading power $W_{\mathrm{LF},i}$, define the LF channel gain excluding transmit power as
\begin{equation}
H_{\mathrm{LF},i}=G_{\mathrm{LF},i}\zeta_{\mathrm F}W_{\mathrm{LF},i}
\left(\frac{\lambda_{\mathrm{LF},i}}{4\pi r_{\mathrm{LF}}(\Psi_{0,i})}\right)^2,
\label{eq:isl-channel-gain}
\end{equation}
where $H_{\mathrm{LF},i}$ denotes the channel power gain of LF link $i$ excluding transmit power, and $G_{\mathrm{LF},i}$, $\zeta_{\mathrm F}$, and $\lambda_{\mathrm{LF},i}$ are its deterministic antenna/link gain, attenuation, and wavelength, respectively.
The LF signal-to-noise ratio (SNR) and capacity are
\begin{equation}
\Gamma_{\mathrm{LF},i}=\frac{P_{\mathrm{LF},i}H_{\mathrm{LF},i}}{B_{\mathrm{LF},i}N_{0,\mathrm F}},\qquad
C_{\mathrm{LF},i}=B_{\mathrm{LF},i}\log_2(1+\Gamma_{\mathrm{LF},i}),
\label{eq:isl-link}
\end{equation}
where $\Gamma_{\mathrm{LF},i}$ and $C_{\mathrm{LF},i}$ denote the SNR and capacity of LF link $i$, respectively.
The deterministic-ISL model is obtained by setting $W_{\mathrm{LF},i}=1$.
\begin{definition}[Scheduled End-to-End Service] \label{def:scheduled-e2e-service}
Consider a finite associated user set with statistical channel information fixed during one scheduling interval. For access threshold $\gamma_{\mathrm A}$ and LF threshold $\gamma_{\mathrm{LF}}$, a scheduled leader pair $(u,\mathrm L)$ is covered when $\Gamma_{u,\mathrm L}^{\mathrm A}\geq\gamma_{\mathrm A}$. A scheduled follower pair $(u,(\mathrm F,i))$ is end-to-end covered when both $\Gamma_{u,(\mathrm F,i)}^{\mathrm A}\geq\gamma_{\mathrm A}$ and $\Gamma_{\mathrm{LF},i}\geq\gamma_{\mathrm{LF}}$. Its instantaneous delivered rate is
\begin{equation}
C_{u,r}^{\mathrm E}=\begin{cases}C_{u,\mathrm L}^{\mathrm A},&r=\mathrm L,\\ \min\{C_{u,r}^{\mathrm A},C_{\mathrm{LF},i}\},&r=(\mathrm F,i).\end{cases},
\label{eq:scheduled-e2e-rate}
\end{equation}
where $C_{u,r}^{\mathrm E}$ denotes the instantaneous rate delivered to UE $u$ through branch $r$, and superscript $\mathrm E$ labels an end-to-end quantity.
Coverage is averaged over fast fading and external scheduling states, conditional on the slowly varying serving geometry and a feasible resource tuple.
\end{definition}
Let $t$ index slots and let $\overline R_u(t)$ denote the exponentially averaged rate of UE $u$ through slot $t$. It evolves as
\begin{equation}
\overline R_u(t+1)=(1-\beta)\overline R_u(t)+\beta\sum_{r\in\Rset_0}x_{0,u,r}(t)C_{u,r}^{\mathrm E}(t),
\label{eq:long-term-rate-update}
\end{equation}
where $0<\beta\leq1$ is the averaging step. The quantities $x_{0,u,r}(t)$ and $C_{u,r}^{\mathrm E}(t)$ are the assignment indicator and delivered rate in slot $t$, respectively. Weighted proportional fairness uses $\sum_{u\in\Uset_0}w_u\log(\epsilon+\overline R_u)$, where $w_u>0$ is the service weight and $\epsilon>0$ prevents a singular logarithm \cite{kelly1997proportional}.

\section{Performance Analysis}
This section derives the interference, coverage, and rate distributions. In the equal-reference-gain analytical case, nearest-visible-leader association determines the conditional locations of the nonserving clusters. These clusters generate joint interference across scheduled RBs. All probabilities and rates are conditioned on a visible serving leader, as specified in Section~\ref{sec: sys mod}.

\subsection{Conditional Geometry of Serving and Interfering Clusters}
Because the satellites lie on an orbital sphere, the contact angle in Definition~\ref{def:contact-angle} determines the communication distance.

We first derive the serving-leader contact-angle distribution and the conditional distribution of each external leader. These distributions provide the geometric averages used in the interference analysis.

For the homogeneous spherical BPP leader model conditioned on the visible serving-leader event, denote by $p_{\mathrm{vis,L}}$ the probability that at least one leader is visible. Standard spherical order statistics \cite{okati2020downlink} give
\begin{equation}
p_{\mathrm{vis,L}}
=1-\left(\frac{1+\cos\theta_{\max}}{2}\right)^{\NL}.
\label{eq:leader-visibility-probability}
\end{equation}
Conditional on this event, the serving angle has density
\begin{equation}
f_{\Theta_0\mid\mathrm{vis}}(\theta_0)
=\frac{\frac{\NL}{2}\sin\theta_0
\left(\frac{1+\cos\theta_0}{2}\right)^{\NL-1}}
{p_{\mathrm{vis,L}}},
\quad 0\leq\theta_0\leq\theta_{\max},
\label{eq:serving-angle-pdf}
\end{equation}
where $f_{\Theta_0\mid\mathrm{vis}}(\theta_0)$ denotes the conditional density of serving angle $\Theta_0$ evaluated at $\theta_0$, and $\mathrm{vis}$ denotes the event that at least one leader is visible.
Given $\Theta_0=\theta_0$, the $\NL-1$ non-serving leader angles are conditionally independent with common density
\begin{equation}
f_{\Theta\mid\Theta_0}(\theta\mid\theta_0)
=\frac{\sin\theta}{1+\cos\theta_0},
\quad \theta_0<\theta\leq\pi,
\label{eq:nonserving-angle-pdf}
\end{equation}
where $f_{\Theta\mid\Theta_0}(\theta\mid\theta_0)$ denotes the conditional density of a generic external-leader angle $\Theta$ given serving angle $\Theta_0=\theta_0$.
Equations~\eqref{eq:serving-angle-pdf} and \eqref{eq:nonserving-angle-pdf} provide the serving-angle and conditional external-parent densities used below.

The follower contact angle depends on the position of the UE relative to the spherical cap centered at its parent leader. For a contact-angle threshold $0\leq\vartheta\leq\pi$, define
\begin{equation}
\chi(\vartheta;\theta,\psi)=
\frac{\cos\vartheta-\cos\theta\cos\psi}{\sin\theta\sin\psi}
\label{eq:azimuth-threshold}
\end{equation}
where $\chi(\vartheta;\theta,\psi)$ denotes the azimuth threshold induced by the spherical law of cosines for contact-angle limit $\vartheta$, parent angle $\theta$, and polar offset $\psi$. Using this threshold, define the admissible-azimuth fraction as
\begin{equation}
\nu_{\Phi}(\vartheta;\theta,\psi)=
\begin{cases}
1, &\chi(\vartheta;\theta,\psi)\leq-1,\\
\arccos(\chi(\vartheta;\theta,\psi))/\pi, &|\chi(\vartheta;\theta,\psi)|<1,\\
0, &\chi(\vartheta;\theta,\psi)\geq1.
\end{cases}
\label{eq:azimuth-fraction}
\end{equation}
where $\nu_{\Phi}(\vartheta;\theta,\psi)$ denotes the fraction of azimuths for which a follower offset by $(\psi,\phi)$ has contact angle at most $\vartheta$. When $\sin\theta\sin\psi=0$, the follower angle is deterministic and $\nu_{\Phi}$ is evaluated directly.

For $0<\theta_{\mathrm{c}}\leq\theta_{\max}$, given a parent leader at contact angle $\theta$, the conditional CDF of a follower contact angle follows from the cited spherical-cap kernel \cite{wang2022conditionalAngle,ru2026follower} as
\begin{equation}
F_{\Theta^{\mathrm{F}}\mid\Theta}(\vartheta\mid\theta)
=\int_0^{\theta_{\mathrm{c}}}\nu_{\Phi}(\vartheta;\theta,\psi)
\frac{\sin\psi}{1-\cos\theta_{\mathrm{c}}}\mathrm{d}\psi,
\label{eq:follower-contact-cdf}
\end{equation}
where $F_{\Theta^{\mathrm F}\mid\Theta}(\vartheta\mid\theta)$ denotes the conditional CDF of follower contact angle $\Theta^{\mathrm F}$ at threshold $\vartheta$, given parent angle $\Theta=\theta$.
\textbf{Case 1 (complete cap visibility):} If $0\leq\theta\leq\theta_{\max}-\theta_{\mathrm{c}}$, the complete follower cap is visible and $F_{\Theta^{\mathrm{F}}\mid\Theta}(\theta_{\max}\mid\theta)=1$.

\textbf{Case 2 (partial boundary intersection):} If $\theta_{\max}-\theta_{\mathrm{c}}<\theta< \theta_{\max}+\theta_{\mathrm{c}}$, the visible region partially intersects the follower cap and \eqref{eq:follower-contact-cdf} gives a probability in $(0,1)$.

\textbf{Case 3 (disjoint or tangent caps):} If $\theta\geq\theta_{\max}+\theta_{\mathrm{c}}$, the two caps do not overlap with positive area and $F_{\Theta^{\mathrm{F}}\mid\Theta}(\theta_{\max}\mid\theta)=0$. These three cases are mutually exclusive and exhaustive for $0\leq\theta\leq\pi$ under $0<\theta_{\mathrm{c}}\leq\theta_{\max}$.
Equation~\eqref{eq:follower-contact-cdf} provides the follower-visibility probability and the angular kernel used in the serving-branch and interference averages. Case 2 accounts for visible follower interferers whose parent leaders lie outside the visible region.
\subsection{Joint Correlated-Interference Characterization}
For $s\geq0$, let $\mathcal{M}_W(s)=\E[\exp(-sW)]$ be the ground-link fading Laplace transform. The SR CDF in \eqref{eq:sr-cdf} is a Gamma-mixture representation, which yields
\begin{equation}
\mathcal{M}_W(s)=
\frac{c_{\mathrm{SR}}^m(1+2b_{\mathrm s}s)^{m-1}}
{(c_{\mathrm{SR}}+2b_{\mathrm s}s)^m},
\qquad
c_{\mathrm{SR}}=\frac{2b_{\mathrm s}m}{2b_{\mathrm s}m+\Omega}.
\label{eq:sr-laplace-transform}
\end{equation}
Here, $c_{\mathrm{SR}}$ is the SR mixture constant inherited from \eqref{eq:sr-cdf}. Consider a finite tagged collection $\mathcal T=\{(u_q,r_q):q=1,\ldots,N_{\mathrm I}\}$ of cochannel UE--branch states, and let $\Ivec=(I_1,\ldots,I_{N_{\mathrm I}})^{\mathsf T}$ collect their interference powers. The serving condition $\mathcal C_0$ contains the tagged UE positions, serving-cluster geometry, and association event. An external leader is represented by its position $\bm x$ on the orbital sphere $\mathbb S_{R_{\mathrm S}}^2$, with conditional density $f_{\bm X\mid\mathcal C_0}(\bm x\mid\mathcal C_0)$.

Let $\bm\psi=(\psi_1,\ldots,\psi_{\NF})$ and $\bm\phi=(\phi_1,\ldots,\phi_{\NF})$ collect the follower offsets of one external cluster. Their joint spherical-cap measure is
\begin{equation}
\mathrm dF_{\mathrm c}(\bm\psi,\bm\phi)=\prod_{i=1}^{\NF}\frac{\sin\psi_i}{2\pi(1-\cos\theta_{\mathrm c})}\,\mathrm d\phi_i\,\mathrm d\psi_i,
\label{eq:joint-follower-offset-measure}
\end{equation}
where $\mathrm dF_{\mathrm c}$ is supported on $0\leq\psi_i\leq\theta_{\mathrm c}$ and $0\leq\phi_i<2\pi$ for every follower $i$. For fixed $(\bm x,\bm\psi,\bm\phi)$ and fixed statistical channel information, let $\sigma\in\mathfrak S(\bm x,\bm\psi,\bm\phi)$ denote a feasible external-cluster scheduling state. The state specifies the associated user set, follower activity, the user $v_r(\sigma)$ selected by each active branch $r$, its resource allocation, and the corresponding steering vector. Because the user and branch sets are finite, $\mathfrak S$ is finite. Its conditional probability is $\pi_{\sigma}(\bm x,\bm\psi,\bm\phi\mid\mathcal C_0)$, with
\begin{equation}
\sum_{\sigma\in\mathfrak S(\bm x,\bm\psi,\bm\phi)}\pi_{\sigma}(\bm x,\bm\psi,\bm\phi\mid\mathcal C_0)=1.
\label{eq:scheduling-state-probability}
\end{equation}
For component $q$, let $\vartheta_q^{\mathrm I}(\bm x,\bm\psi,\bm\phi)$ be the contact angle from the color-matched external branch $r_q$ to UE $u_q$. Conditional on state $\sigma$, its deterministic interference coefficient excluding SR fading is
\begin{equation}
\begin{split}
\ell_q^{\mathrm I}(\bm x,\bm\psi,\bm\phi,\sigma)
&=\mathsf V_{r_q\rightarrow u_q}\varpi_{r_q}(\sigma)p_{v_{r_q}(\sigma),r_q}(\sigma)\\[-1mm]
&\quad\times G_0\zeta_{\mathrm U}A_{r_q,v_{r_q}(\sigma)\rightarrow u_q}(\sigma)
\left(\frac{\lambda_{r_q}}{4\pi r_{\mathrm U}(\vartheta_q^{\mathrm I})}\right)^2.
\end{split}
\label{eq:conditional-interference-coefficient}
\end{equation}
Here, $\ell_q^{\mathrm I}$ is the received interference power per unit fading power, $\mathsf V_{r_q\rightarrow u_q}$ is the link indicator in \eqref{eq:branch-link-visibility}, and $\varpi_{r_q}(\sigma)$ is the endogenous activity of branch $r_q$ in state $\sigma$. Moreover, $p_{v_{r_q}(\sigma),r_q}(\sigma)$ is the power assigned by branch $r_q$ to UE $v_{r_q}(\sigma)$, and $A_{r_q,v_{r_q}(\sigma)\rightarrow u_q}(\sigma)$ is its off-axis array gain toward tagged UE $u_q$. The cluster contribution is $Y_q=\ell_q^{\mathrm I}W_q$, where $W_q$ is the SR fading power from the external branch to UE $u_q$. Conditional independence of the ground-link fading powers gives the explicit color-matching cluster transform
\begin{equation}
\begin{split}
\Upsilon(\bm s\mid\bm x,\mathcal C_0)
&=\int\sum_{\sigma\in\mathfrak S(\bm x,\bm\psi,\bm\phi)}\pi_{\sigma}(\bm x,\bm\psi,\bm\phi\mid\mathcal C_0)\\[-1mm]
&\quad\times\prod_{q=1}^{N_{\mathrm I}}\mathcal M_W\!\left(s_q\ell_q^{\mathrm I}(\bm x,\bm\psi,\bm\phi,\sigma)\right)\mathrm dF_{\mathrm c}(\bm\psi,\bm\phi).
\end{split}
\label{eq:scheduled-cluster-kernel}
\end{equation}
where $\Upsilon(\bm s\mid\bm x,\mathcal C_0)$ averages the finite scheduling states and all follower offsets of one color-matching cluster, and $\bm s=(s_1,\ldots,s_{N_{\mathrm I}})^{\mathsf T}\succeq\bm0$ is the nonnegative transform-argument vector. The integral in \eqref{eq:scheduled-cluster-kernel} is over the support of \eqref{eq:joint-follower-offset-measure}.

The common cluster color $Q_j$ is averaged only after the joint branch product. Accordingly, define the reuse-color-averaged kernel
\begin{equation}
\mathcal G(\bm s,\bm x\mid\mathcal C_0)=1-\frac1K+\frac1K\Upsilon(\bm s\mid\bm x,\mathcal C_0),
\label{eq:single-cluster-lt-kernel}
\end{equation}
where $\mathcal G(\bm s,\bm x\mid\mathcal C_0)$ is the transform of one external cluster after averaging its common reuse mark.

\begin{theorem}[Joint Load-Marked Interference Transform] \label{thm:joint-interference-lt}
Consider the finite spherical BPP, association rule, UPA steering, OFDMA scheduling, and fixed cluster resources specified in Section~II. Condition on $\mathcal C_0$, and assume that the $\NL-1$ external clusters have conditionally independent and identically distributed parent positions and mark collections, while all active branches in each cluster share one reuse color. Then the joint conditional Laplace transform of $\Ivec$ is
\begin{equation}
\Lcal_{\Ivec}(\bm s\mid\mathcal C_0)=\left[\int_{\mathbb S_{R_{\mathrm S}}^2}\mathcal G(\bm s,\bm x\mid\mathcal C_0)f_{\bm X\mid\mathcal C_0}(\bm x\mid\mathcal C_0)\,\mathrm d\bm x\right]^{\NL-1}.
\label{eq:multiuser-joint-interference-lt}
\end{equation}
The result is exact for every finite scheduling-state distribution in \eqref{eq:scheduling-state-probability} and does not require independence among the $N_{\mathrm I}$ interference components. The differential $\mathrm d\bm x$ in \eqref{eq:multiuser-joint-interference-lt} denotes the surface-area measure on the orbital sphere.
\end{theorem}
\begin{IEEEproof}
See Appendix~\ref{app:joint-lt}.
\end{IEEEproof}

\begin{corollary}[Tagged-UE Spherical Reduction] \label{cor:tagged-ue-transform}
For one tagged UE associated with its nearest visible leader at angle $\Theta_0=\theta_0$, rotational symmetry reduces \eqref{eq:multiuser-joint-interference-lt} to
\begin{equation}
\Lcal_{\Ivec}(\bm{s}\mid\theta_0)=\left[\int_{\theta_0}^{\pi}\mathcal{G}(\bm{s},\theta\mid\theta_0)\frac{\sin\theta}{1+\cos\theta_0}\mathrm{d}\theta\right]^{\NL-1},
\label{eq:joint-interference-lt}
\end{equation}
where $\mathcal G(\bm s,\theta\mid\theta_0)$ is \eqref{eq:single-cluster-lt-kernel} averaged over the external-parent azimuth at contact angle $\theta$.
\end{corollary}
\begin{IEEEproof}
Substituting the conditional angle density in \eqref{eq:nonserving-angle-pdf} into \eqref{eq:multiuser-joint-interference-lt} gives the result. The azimuth average is included in $\mathcal G(\bm s,\theta\mid\theta_0)$.
\end{IEEEproof}

The transform also gives an exact measure of load- and reuse-induced dependence. Define the color-matching transform averaged over an external parent as
\begin{equation}
\overline\Upsilon(\bm s\mid\mathcal C_0)=\int_{\mathbb S_{R_{\mathrm S}}^2}\Upsilon(\bm s\mid\bm x,\mathcal C_0)f_{\bm X\mid\mathcal C_0}(\bm x\mid\mathcal C_0)\,\mathrm d\bm x.
\label{eq:parent-averaged-cluster-transform}
\end{equation}
For components $q$ and $\ell$, define the first and cross raw moments of one color-matching external cluster as
\begin{equation}
m_q=-\left.\frac{\partial\overline\Upsilon}{\partial s_q}\right|_{\bm s=\bm0},\qquad m_{q\ell}=\left.\frac{\partial^2\overline\Upsilon}{\partial s_q\partial s_\ell}\right|_{\bm s=\bm0},
\label{eq:load-marked-single-cluster-moments}
\end{equation}
where $m_q=\E[Y_q\mid\mathcal C_0]$ and $m_{q\ell}=\E[Y_qY_\ell\mid\mathcal C_0]$. Setting $q=\ell$ gives the second raw moment.

\begin{proposition}[Conditional Load-Marked Interference Moments] \label{prop:load-marked-interference-moments}
Under the assumptions of Theorem~\ref{thm:joint-interference-lt}, the conditional aggregate mean and covariance are
\begin{align}
\E[I_q\mid\mathcal C_0]&=\frac{\NL-1}{K}m_q,\label{eq:load-marked-interference-mean}\\
\operatorname{Cov}(I_q,I_\ell\mid\mathcal C_0)&=(\NL-1)\left(\frac{m_{q\ell}}{K}-\frac{m_qm_\ell}{K^2}\right).
\label{eq:load-marked-interference-covariance}
\end{align}
For $q\ne\ell$, if the two RBs instead select reuse colors independently, their covariance is
\begin{equation}
\operatorname{Cov}_{\mathrm{ind}}(I_q,I_\ell\mid\mathcal C_0)=\frac{\NL-1}{K^2}(m_{q\ell}-m_qm_\ell),
\label{eq:independent-color-covariance}
\end{equation}
and hence
\begin{equation}
\begin{split}
&\operatorname{Cov}(I_q,I_\ell\mid\mathcal C_0)-\operatorname{Cov}_{\mathrm{ind}}(I_q,I_\ell\mid\mathcal C_0)\\
&\qquad=\frac{(\NL-1)(K-1)}{K^2}m_{q\ell}\geq0.
\end{split}
\label{eq:shared-color-covariance-gap}
\end{equation}
Here, $\operatorname{Cov}(\cdot,\cdot\mid\mathcal C_0)$ denotes conditional covariance and the subscript $\mathrm{ind}$ identifies independent per-RB colors. Thus, the common cluster color adds a nonnegative cross-RB covariance term that remains after conditioning on the serving geometry.
\end{proposition}
\begin{IEEEproof}
See Appendix~\ref{app:load-marked-moments}.
\end{IEEEproof}

\begin{remark}[Degenerate Models]
Setting $M=1$ gives isotropic antennas. Replacing $A_{j,r,v\rightarrow u}$ by $g_{\mathrm I}$ gives the fixed-beam reference, and replacing the endogenous $\varpi_{j,r}$ by an independent Bernoulli mark recovers the original traffic abstraction. With $K=1$, the covariance gap in \eqref{eq:shared-color-covariance-gap} vanishes because every cluster uses the same color under both color models.
\end{remark}

\subsection{Interference-Aware Coverage Analysis}
The joint transform in Theorem~\ref{thm:joint-interference-lt} yields simultaneous SR-link coverage without recovering a multidimensional interference density. Define the SR mixture ratio $q_{\mathrm{SR}}$ and the $\kappa$-th mixture weight $\omega_{\kappa}$ as
\begin{equation}
q_{\mathrm{SR}}=\frac{\Omega}{2b_{\mathrm s}m+\Omega},\qquad
\omega_{\kappa}=c_{\mathrm{SR}}^m\frac{(m)_{\kappa}}{\kappa!}q_{\mathrm{SR}}^{\kappa}.
\label{eq:sr-mixture-weight}
\end{equation}
The nonnegative weights satisfy $\sum_{\kappa=0}^{\infty}\omega_{\kappa}=1$. For component $q$ associated with tagged pair $(u_q,r_q)$, define the deterministic desired-link factor $\ell_q^{\mathrm D}=G_0\zeta_{\mathrm U}A_{r_q,u_q}(\lambda_{r_q}/(4\pi d_{u_q,r_q}))^2$, allocated bandwidth $b_q=b_{0,u_q,r_q}$, allocated power $p_q=p_{0,u_q,r_q}$, and access threshold $\gamma_q$. The threshold-scaled transform argument is
\begin{equation}
a_q(\gamma_q)=\frac{\gamma_q}{2b_{\mathrm s}p_q\ell_q^{\mathrm D}},
\label{eq:scheduled-lt-argument}
\end{equation}
where $a_q(\gamma_q)$ is the Laplace-transform argument for component $q$. For a nonempty component set $\mathcal K\subseteq\{1,\ldots,N_{\mathrm I}\}$, define the noise-weighted joint transform
\begin{equation}
\mathcal H_{\mathcal K}(\bm s\mid\mathcal C_0)=\exp\!\left(-\sum_{q\in\mathcal K}s_qb_qN_{0,\mathrm U}\right)\Lcal_{\Ivec_{\mathcal K}}(\bm s\mid\mathcal C_0),
\label{eq:noise-weighted-joint-transform}
\end{equation}
where $\Ivec_{\mathcal K}=(I_q:q\in\mathcal K)$ is the interference subvector and $\mathcal H_{\mathcal K}$ includes its deterministic receiver-noise powers. For nonnegative integer vectors $\bm n=(n_q:q\in\mathcal K)$ and $\bm\kappa=(\kappa_q:q\in\mathcal K)$, define
\begin{equation}
\mathfrak D_{\mathcal K,\bm n}(\bm a)=\left.\left[\prod_{q\in\mathcal K}\frac{(-a_q)^{n_q}}{n_q!}\frac{\partial^{n_q}}{\partial s_q^{n_q}}\right]\mathcal H_{\mathcal K}(\bm s\mid\mathcal C_0)\right|_{s_q=a_q,\ q\in\mathcal K},
\label{eq:mixed-coverage-derivative}
\end{equation}
where $\mathfrak D_{\mathcal K,\bm n}(\bm a)$ is a mixed derivative of total order $\sum_{q\in\mathcal K}n_q$, and $\bm a=(a_q(\gamma_q):q\in\mathcal K)$.

\begin{theorem}[Joint Scheduled Access and End-to-End Coverage] \label{thm:scheduled-coverage-rate}
Condition on $\mathcal C_0$ and a feasible fixed resource tuple $\{(b_q,p_q):q\in\mathcal K\}$. Suppose that desired access links have independent SR fading and are independent of $\Ivec_{\mathcal K}$. Then the probability that every scheduled pair in $\mathcal K$ exceeds its access threshold is
\begin{equation}
P_{\mathcal K}^{\mathrm A}(\bm\gamma\mid\mathcal C_0)=\sum_{\bm\kappa\in\mathbb N_0^{|\mathcal K|}}\left(\prod_{q\in\mathcal K}\omega_{\kappa_q}\right)\sum_{\bm0\preceq\bm n\preceq\bm\kappa}\mathfrak D_{\mathcal K,\bm n}(\bm a),
\label{eq:joint-scheduled-access-coverage}
\end{equation}
where $\bm\gamma=(\gamma_q:q\in\mathcal K)$ is the access-threshold vector, $\mathbb N_0$ is the set of nonnegative integers, and $\bm0\preceq\bm n\preceq\bm\kappa$ means $0\leq n_q\leq\kappa_q$ for every $q$. If all follower LF fading variables are mutually independent and independent of the access links, the corresponding joint end-to-end coverage is
\begin{equation}
P_{\mathcal K}^{\mathrm E}(\bm\gamma,\bm\gamma_{\mathrm{LF}}\mid\mathcal C_0)=P_{\mathcal K}^{\mathrm A}(\bm\gamma\mid\mathcal C_0)\prod_{\substack{q\in\mathcal K:\ r_q=(\mathrm F,i_q)}}P_{i_q}^{\mathrm{LF}}(\gamma_{\mathrm{LF},q}),
\label{eq:joint-scheduled-e2e-coverage}
\end{equation}
where $P_i^{\mathrm{LF}}(\gamma)=\Pr\{\Gamma_{\mathrm{LF},i}>\gamma\}$, $i_q$ is the follower index in $r_q=(\mathrm F,i_q)$, and $\bm\gamma_{\mathrm{LF}}=(\gamma_{\mathrm{LF},q}:r_q\text{ is a follower})$ contains the LF thresholds. Let $P_{\mathcal K}^{\mathrm A,(\kappa_{\max})}$ denote \eqref{eq:joint-scheduled-access-coverage} with every SR mixture truncated after index $\kappa_{\max}$. Then
\begin{equation}
\left|P_{\mathcal K}^{\mathrm A}-P_{\mathcal K}^{\mathrm A,(\kappa_{\max})}\right|\leq1-\left(\sum_{\kappa=0}^{\kappa_{\max}}\omega_{\kappa}\right)^{|\mathcal K|},
\label{eq:joint-coverage-truncation-bound}
\end{equation}
and the same bound applies to \eqref{eq:joint-scheduled-e2e-coverage} because every LF factor is at most one.
\end{theorem}
\begin{IEEEproof}
See Appendix~\ref{app:scheduled-coverage-rate}.
\end{IEEEproof}

\begin{corollary}[Scheduled-Pair Coverage] \label{cor:scheduled-pair-coverage}
For one scheduled pair $(u,r)$ and access threshold $\gamma$, let $\ell_{u,r}^{\mathrm D}$ be its desired-link factor, let $a_{u,r}(\gamma)=\gamma/(2b_{\mathrm s}p_{0,u,r}\ell_{u,r}^{\mathrm D})$, and let $\mathcal L_{I_{u,r}}(s)$ be the corresponding marginal of Theorem~\ref{thm:joint-interference-lt}. Its access coverage is
\begin{equation}
\begin{split}
P_{u,r}^{\mathrm A}(\gamma)=\sum_{\kappa=0}^{\infty}\omega_{\kappa}\sum_{n=0}^{\kappa}\frac{[-a_{u,r}(\gamma)]^n}{n!}\\[-1mm]
{}\times\left.\frac{\partial^n}{\partial s^n}\left[e^{-sb_{0,u,r}N_{0,\mathrm U}}\mathcal L_{I_{u,r}}(s)\right]\right|_{s=a_{u,r}(\gamma)}.
\end{split}
\label{eq:scheduled-access-coverage}
\end{equation}
where $P_{u,r}^{\mathrm A}(\gamma)$ is the scheduled-pair access coverage, $n$ is the derivative order, and $s$ is the scalar transform argument. Its end-to-end coverage at thresholds $(\gamma_{\mathrm A},\gamma_{\mathrm{LF}})$ is
\begin{equation}
P_{u,r}^{\mathrm E}=\begin{cases}P_{u,\mathrm L}^{\mathrm A}(\gamma_{\mathrm A}),&r=\mathrm L,\\ P_{u,(\mathrm F,i)}^{\mathrm A}(\gamma_{\mathrm A})P_i^{\mathrm{LF}}(\gamma_{\mathrm{LF}}),&r=(\mathrm F,i).
\end{cases}
\label{eq:scheduled-e2e-coverage}
\end{equation}
where $P_{u,r}^{\mathrm E}$ denotes the end-to-end coverage probability of scheduled pair $(u,r)$.
\end{corollary}
\begin{IEEEproof}
Set $\mathcal K=\{q\}$ in \eqref{eq:joint-scheduled-access-coverage}. Equation~\eqref{eq:joint-scheduled-e2e-coverage} then gives \eqref{eq:scheduled-e2e-coverage}.
\end{IEEEproof}

For delivered-rate level $y\geq0$, define the access and LF threshold maps
\begin{equation}
\eta_{u,r}^{\mathrm A}(y)=2^{y/b_{0,u,r}}-1,\qquad \eta_i^{\mathrm{LF}}(y)=2^{y/B_{\mathrm{LF},i}}-1,
\label{eq:scheduled-rate-threshold-maps}
\end{equation}
where $\eta_{u,r}^{\mathrm A}(y)$ and $\eta_i^{\mathrm{LF}}(y)$ are the SINR and SNR thresholds equivalent to access and LF rates exceeding $y$, respectively. The end-to-end rate survival function of one scheduled pair is
\begin{equation}
T_{u,r}^{\mathrm E}(y)=\begin{cases}P_{u,\mathrm L}^{\mathrm A}(\eta_{u,\mathrm L}^{\mathrm A}(y)),&r=\mathrm L,\\ P_{u,(\mathrm F,i)}^{\mathrm A}(\eta_{u,(\mathrm F,i)}^{\mathrm A}(y))P_i^{\mathrm{LF}}(\eta_i^{\mathrm{LF}}(y)),&r=(\mathrm F,i),
\end{cases}
\label{eq:scheduled-rate-survival}
\end{equation}
where $T_{u,r}^{\mathrm E}(y)=\Pr\{C_{u,r}^{\mathrm E}>y\mid x_{0,u,r}=1,\mathcal C_0\}$.

\begin{theorem}[Stationary Scheduled-UE Rate] \label{thm:scheduled-long-term-rate}
Assume that the joint scheduling, channel, and interference process is stationary and ergodic, and let $\pi_{u,r}=\Pr\{x_{0,u,r}(t)=1\}$ be the stationary fraction of slots in which branch $r$ serves UE $u$. The conditional mean delivered rate of pair $(u,r)$ and the long-term UE rate are
\begin{align}
\overline C_{u,r}^{\mathrm E}&=\int_0^{\infty}T_{u,r}^{\mathrm E}(y)\,\dd y,\label{eq:mean-scheduled-branch-rate}\\
\overline R_u&=\sum_{r\in\Rset_0}\pi_{u,r}\overline C_{u,r}^{\mathrm E}=\sum_{r\in\Rset_0}\pi_{u,r}\int_0^{\infty}T_{u,r}^{\mathrm E}(y)\,\dd y,
\label{eq:stationary-user-rate}
\end{align}
where $\overline C_{u,r}^{\mathrm E}$ is the conditional mean rate delivered by scheduled pair $(u,r)$ and $\overline R_u$ is the stationary long-term rate of UE $u$. Thus, the stationary average includes fading, correlated interference, scheduling activity, and the LF bottleneck.
\end{theorem}
\begin{IEEEproof}
See Appendix~\ref{app:scheduled-long-term-rate}.
\end{IEEEproof}

\section{Multiuser Scheduling and Resource Allocation}\label{sec:scheduling-allocation}
We now optimize multiuser scheduling and resource allocation under the fixed cluster bandwidth and power constraints in \eqref{eq:cluster-resource-constraints}. The reuse factor $K$ specifies the network-wide frequency plan and is therefore treated as a deployment parameter rather than a per-slot optimization variable.
\subsection{Problem Formulation}
\begin{definition}[Feasible Multiuser Slot Policy] \label{def:feasible-policy}
For a finite associated user set $\Uset_0$, fixed reuse factor $K$, coverage target $\eta_{\mathrm c}\in(0,1)$, and branch limits $P_r^{\max}$, a slot policy $(\bm x,\bm z,\bm b,\bm p)$ is feasible when it satisfies \eqref{eq:assignment-constraints} and \eqref{eq:cluster-resource-constraints}, $z_{0,\mathrm L}=1$, $z_{0,(\mathrm F,i)}\leq D_{0,i}$, the variable domains stated in Section~II-B, and
\begin{equation}
P_{u,r}^{\mathrm E}\geq\eta_{\mathrm c}x_{0,u,r},\qquad u\in\Uset_0,\ r\in\Rset_0.
\label{eq:e2e-coverage-constraint}
\end{equation}
Here, the probability is conditioned on the slowly varying serving geometry and averaged over the fast channel and external scheduling state specified in Definition~\ref{def:scheduled-e2e-service}.
\end{definition}
Using the long-term update \eqref{eq:long-term-rate-update}, the per-slot design problem is
\begin{equation}
\scalebox{0.87}{$\displaystyle
\mathcal P_0:\ \max_{\bm x,\bm z,\bm b,\bm p}
\sum_{u\in\Uset_0}w_u\log\!\left(\epsilon+\overline R_u(t+1)\right)
\quad\mathrm{s.t.}\ \text{Definition~\ref{def:feasible-policy}.}
$}
\label{eq:multiuser-problem}
\end{equation}
where $\mathcal P_0$ denotes the per-slot weighted proportional-fair design problem and the optimization vectors $(\bm x,\bm z,\bm b,\bm p)$ collect all serving-cluster assignment, activation, bandwidth, and power variables. The binary assignment and activation variables make \eqref{eq:multiuser-problem} combinatorial, while the coverage probabilities depend on common interference samples.
\subsection{Sample-Based CVaR-Constrained Allocation}
For a fixed assignment and active set, consider $S$ common channel and interference samples indexed by $\tau\in\{1,\ldots,S\}$. Let $g_{u,r}^{(\tau)}$ be the desired power gain excluding transmit power, and let $\iota_{u,r}^{(\tau)}$ be the interference-plus-noise spectral density. The corresponding access rate is
\begin{equation}
c_{u,r}^{(\tau)}(b,p)=b\log_2\!\left(1+\frac{pg_{u,r}^{(\tau)}}{b\iota_{u,r}^{(\tau)}}\right),
\label{eq:sampled-access-rate}
\end{equation}
where $c_{u,r}^{(\tau)}(b,p)$ denotes the access rate of pair $(u,r)$ for sample $\tau$, and $b$ and $p$ are the allocated bandwidth and power. This expression is the perspective of a concave logarithm and is jointly concave in $(b,p)$ \cite{boyd2004convex}. For threshold $\gamma_{\mathrm A}$, define the sampled access-outage loss as
\begin{equation}
L_{u,r}^{(\tau)}(b,p)=\gamma_{\mathrm A}b\iota_{u,r}^{(\tau)}-pg_{u,r}^{(\tau)}.
\label{eq:sampled-outage-loss}
\end{equation}
A nonpositive loss is equivalent to satisfying the sampled SINR threshold.
For confidence level $\alpha\geq\eta_{\mathrm c}$, let $\mathcal F_{\mathcal A}=\{i:\exists u,\,(u,(\mathrm F,i))\in\mathcal A\}$ collect the followers used by assignment $\mathcal A$, and let $\mathcal C_{\mathcal A}=\mathcal A\mathbin{\dot\cup}\mathcal F_{\mathcal A}$ be the disjoint index set of access and LF coverage constraints. For $e\in\mathcal C_{\mathcal A}$, define the sampled outage loss
\begin{equation}
\ell_e^{(\tau)}=\begin{cases}
L_{u,r}^{(\tau)}(b_{0,u,r},p_{0,u,r}),&e=(u,r)\in\mathcal A,\\
\gamma_{\mathrm{LF}}-\Gamma_{\mathrm{LF},i}^{(\tau)},&e=i\in\mathcal F_{\mathcal A}.
\end{cases}
\label{eq:unified-cvar-loss}
\end{equation}
where $\ell_e^{(\tau)}$ is the loss of coverage constraint $e$ in sample $\tau$, $\Gamma_{\mathrm{LF},i}^{(\tau)}$ is the sampled LF SNR of follower $i$, and $\dot\cup$ denotes a disjoint union. Following the sample-based CVaR representation in \cite{rockafellar2000cvar}, both types of coverage constraints are conservatively enforced by the unified epigraph
\begin{equation}
\resizebox{0.89\columnwidth}{!}{$\displaystyle
q_e^{(\tau)}\geq\ell_e^{(\tau)}-\xi_e,\quad q_e^{(\tau)}\geq0,\qquad
\xi_e+\frac{1}{(1-\alpha)S}\sum_{\tau=1}^{S}q_e^{(\tau)}\leq0.
$}
\label{eq:unified-cvar-epigraph}
\end{equation}
where $q_e^{(\tau)}$ is the nonnegative excess of sample $\tau$ above the auxiliary threshold $\xi_e\in\mathbb R$. The first two inequalities are imposed for every $e\in\mathcal C_{\mathcal A}$ and $\tau=1,\ldots,S$, and the final inequality is imposed for every $e\in\mathcal C_{\mathcal A}$. For $e=(u,r)$, the loss is affine in the allocated bandwidth and power. For $e=i$, it is fixed by the sampled LF SNR.

For fixed injective assignment $\mathcal A=\{(u,r):x_{0,u,r}=1\}$, introduce served-rate variables $\widetilde R_{u,r}$ and samplewise delivered-rate variables $d_{u,r}^{(\tau)}$. Define $\overline R_u^-=(1-\beta)\overline R_u(t)$. The exact samplewise end-to-end bottleneck and the corresponding average-rate hypograph are
\begin{equation}
\begin{aligned}
0\leq d_{u,r}^{(\tau)}&\leq c_{u,r}^{(\tau)}(b_{0,u,r},p_{0,u,r}),\\
d_{u,r}^{(\tau)}&\leq C_r^{\mathrm{LF},(\tau)},\\
\widetilde R_{u,r}&\leq\frac1S\sum_{\tau=1}^{S}d_{u,r}^{(\tau)}.
\end{aligned}
\label{eq:rate-hypographs}
\end{equation}
where $d_{u,r}^{(\tau)}$ is the rate delivered to UE $u$ through branch $r$ in sample $\tau$, $C_r^{\mathrm{LF},(\tau)}$ is the corresponding forwarding-capacity limit, $C_{\mathrm L}^{\mathrm{LF},(\tau)}=+\infty$, and $C_{(\mathrm F,i)}^{\mathrm{LF},(\tau)}=C_{\mathrm{LF},i}^{(\tau)}$. The first two inequalities hold for $\tau=1,\ldots,S$ and implement $d_{u,r}^{(\tau)}\leq\min\{c_{u,r}^{(\tau)},C_r^{\mathrm{LF},(\tau)}\}$ before sample averaging. For compactness, let $\bm d$ collect the delivered-rate variables, let $\bm q$ collect the access and LF excess variables, let $\bm\xi$ collect their auxiliary thresholds, and set $\bm y=(\bm b,\bm p,\widetilde{\bm R},\bm d,\bm\xi,\bm q)$. The fixed-assignment continuous problem is
\begin{equation}
\resizebox{0.89\columnwidth}{!}{$\displaystyle
\begin{aligned}
\mathcal P_{\mathcal A}:\quad \max_{\bm y}\quad
&\sum_{u\in\Uset_0}w_u\log\!\left(\epsilon+\overline R_u^-+\beta\!\sum_{r:(u,r)\in\mathcal A}\widetilde R_{u,r}\right)\\
\mathrm{s.t.}\quad
&\sum_{(u,r)\in\mathcal A}b_{0,u,r}\leq\Bcl,\quad \sum_{(u,r)\in\mathcal A}p_{0,u,r}\leq P_{\mathrm{cl}},\\
&b_{\min}\leq b_{0,u,r}\leq\Bcl,\quad 0\leq p_{0,u,r}\leq P_r^{\max},\\
&\hspace{29mm}(u,r)\in\mathcal A,\\
&\text{constraints~\eqref{eq:unified-cvar-epigraph} and~\eqref{eq:rate-hypographs}}.
\end{aligned}
$}
\label{eq:fixed-assignment-problem}
\end{equation}
where $\mathcal P_{\mathcal A}$ optimizes bandwidth, power, served and delivered rates, and CVaR variables for the fixed assignment $\mathcal A$, and $b_{\min}>0$ is the scheduled-branch bandwidth lower bound listed in Table~\ref{tab:simulation-parameters}. Constraint \eqref{eq:unified-cvar-epigraph} is imposed for every access pair in $\mathcal A$ and every follower in $\mathcal F_{\mathcal A}$.
\begin{lemma}[Convex Fixed-Assignment Allocation] \label{lem:fixed-assignment-convexity}
For a fixed finite sample set with $\iota_{u,r}^{(\tau)}>0$ and a fixed injective assignment $\mathcal A$, problem \eqref{eq:fixed-assignment-problem} maximizes a concave objective over a convex feasible set. If Slater's condition holds, its KKT conditions are necessary and sufficient for global optimality under the fixed assignment.
\end{lemma}
\begin{IEEEproof}
The sampled access rate in \eqref{eq:sampled-access-rate} is the perspective of a concave logarithm and is therefore jointly concave in bandwidth and power \cite{boyd2004convex}. Hence, the first constraint in \eqref{eq:rate-hypographs} defines a convex hypograph. The remaining rate constraints and the unified CVaR epigraph \eqref{eq:unified-cvar-epigraph} are affine. The objective is a nonnegative weighted sum of logarithms of positive affine functions of $\widetilde{\bm R}$ and is concave. Thus, \eqref{eq:fixed-assignment-problem} is a convex optimization problem in maximization form, and Slater's condition makes its KKT conditions necessary and sufficient \cite{boyd2004convex}.
\end{IEEEproof}
\subsection{Matching, Exchanges, and Follower Activation}
For active branch set $\Rset_{\mathrm a}$, define the incremental proportional-fair score
\begin{equation}
\Delta_{u,r}=w_u\log\frac{\epsilon+(1-\beta)\overline R_u+\beta\widehat C_{u,r}}{\epsilon+(1-\beta)\overline R_u},
\label{eq:matching-score}
\end{equation}
where $\Delta_{u,r}$ denotes the utility increment from assigning branch $r$ to UE $u$, and $\widehat C_{u,r}$ is their equal-resource sampled end-to-end rate. Maximizing $\sum_{u,r}x_{0,u,r}\Delta_{u,r}$ under \eqref{eq:assignment-constraints} is a rectangular assignment problem solved by the Hungarian method \cite{kuhn1955hungarian}. The convex subproblem then evaluates pairwise exchanges and replacements by unscheduled UEs. Follower activation proceeds through single add/drop moves, each of which is accepted only when it increases the proportional-fair utility.
Let $\chi=(\mathcal A,\Rset_{\mathrm a})$ denote a discrete state comprising an injective assignment and its active branch set. The optimized utility associated with this state is
\begin{equation}
\Phi(\chi)=\operatorname{val}(\mathcal P_{\mathcal A}),
\label{eq:optimized-discrete-state-utility}
\end{equation}
where $\operatorname{val}(\mathcal P_{\mathcal A})$ is the optimal objective value of the fixed-assignment problem after applying the active-set constraints in $\Rset_{\mathrm a}$.
\begin{algorithm}[!t]
\caption{Load-aware matching, allocation, and follower activation}
\label{alg:multiuser-allocation}
\begin{algorithmic}[1]
\STATE Initialize $\Rset_{\mathrm a}\leftarrow\{\mathrm L\}$, tolerance $\delta=10^{-4}$, and iteration limit $T_{\max}=50$.
\STATE Compute $\bm\Delta$ from \eqref{eq:matching-score}; obtain an injective user--branch assignment by Hungarian matching.
\STATE Solve the CVaR-constrained convex resource subproblem.
\REPEAT
\STATE Test pairwise UE exchanges and unscheduled-UE replacements; retain the best assignment improvement.
\STATE Toggle each follower once, repeat matching and continuous allocation, and retain the best add/drop move.
\STATE Accept the retained update only if its relative utility gain exceeds $\delta$.
\UNTIL{no update is accepted or $T_{\max}$ iterations are reached}
\STATE \textbf{return} $\bm x$, $\bm z$, $\bm b$, and $\bm p$.
\end{algorithmic}
\end{algorithm}

For $\NU=|\Uset_0|$, the number of follower active sets and partial injective assignments is finite and satisfies
\begin{equation}
|\mathfrak X|\leq\sum_{a=0}^{\NF}\binom{\NF}{a}\sum_{k=0}^{\min\{1+a,\NU\}}\binom{1+a}{k}\frac{\NU!}{(\NU-k)!},
\label{eq:finite-discrete-state-bound}
\end{equation}
where $\mathfrak X$ is the set of feasible discrete states, $a$ is the number of active followers, and $k$ is the number of active branches assigned to distinct UEs.

\begin{definition}[$\delta$-Exchange-Stable Assignment] \label{def:exchange-stability}
For a fixed finite sample set and active branch set, let $\mathcal N_{\mathrm{ex}}(\chi)$ contain every feasible state obtained from $\chi$ by one pairwise exchange of scheduled UEs or by replacing one scheduled UE with one unscheduled UE, followed by solving \eqref{eq:fixed-assignment-problem}. The assignment in $\chi$ is $\delta$-exchange-stable when
\begin{equation}
\Phi(\chi')-\Phi(\chi)\leq\delta\max\{1,|\Phi(\chi)|\},\qquad \chi'\in\mathcal N_{\mathrm{ex}}(\chi),
\label{eq:exchange-stability-condition}
\end{equation}
where $\delta>0$ is the relative improvement tolerance.
\end{definition}

If $\chi^{(t)}$ and $\chi^{(t+1)}$ are consecutive accepted states, Algorithm~\ref{alg:multiuser-allocation} applies the rule
\begin{equation}
\Phi(\chi^{(t+1)})-\Phi(\chi^{(t)})>\delta\max\{1,|\Phi(\chi^{(t)})|\},
\label{eq:monotone-acceptance-rule}
\end{equation}
where $t$ is the outer-iteration index. The same test is used for an assignment exchange, a scheduled/unscheduled replacement, or a one-follower add/drop move.

\begin{theorem}[Termination, Stationarity, and Complexity] \label{thm:algorithm-properties}
Consider Algorithm~\ref{alg:multiuser-allocation} for exact Hungarian steps. Under \eqref{eq:monotone-acceptance-rule}, the uncapped sequence contains at most $|\mathfrak X|-1$ accepted transitions and therefore terminates. If termination occurs because no candidate is accepted, the final assignment is $\delta$-exchange-stable and every one-follower add/drop candidate also fails the acceptance test. If the final subproblem satisfies Slater's condition, its continuous variables satisfy the KKT conditions of \eqref{eq:fixed-assignment-problem}, which are necessary and sufficient for that fixed assignment by Lemma~\ref{lem:fixed-assignment-convexity}. Let $R_{\mathrm a}=|\Rset_{\mathrm a}|$, $n_{\mathrm a}=\max\{\NU,R_{\mathrm a}\}$, $T_{\mathrm e}$ be the exchange-round limit, and $C_{\mathrm{cvx}}(S,R_{\mathrm a})$ be the cost of one convex solve. Let $E=1+T_{\mathrm e}[R_{\mathrm a}(R_{\mathrm a}-1)/2+R_{\mathrm a}(\NU-R_{\mathrm a})_+]$ denote the convex-solve count multiplier per active set. The worst-case complexity is
\begin{equation}
\mathcal O\!\left(T_{\max}(\NF+1)\left[n_{\mathrm a}^3+E C_{\mathrm{cvx}}(S,R_{\mathrm a})\right]\right).
\label{eq:algorithm-complexity}
\end{equation}
\end{theorem}
\begin{IEEEproof}
See Appendix~\ref{app:algorithm-properties}.
\end{IEEEproof}
The exhaustive-search comparison is restricted to cases with at most six UEs and four active branches. For each reuse factor $K$, Algorithm~\ref{alg:multiuser-allocation} is solved separately under the corresponding frequency plan.

\section{Numerical Results}
We validate the interference analysis against Monte Carlo (MC) simulations and then examine beam alignment, scheduling, follower population, and orbital motion. Unless otherwise stated, the parameters follow Table~\ref{tab:simulation-parameters}. Transmissions from the same external cluster share one reuse state in each MC realization.

\subsection{Validation of the Correlated-Interference Analysis}
\begin{figure}[!ht]
\centering
\includegraphics[width=0.9\linewidth]{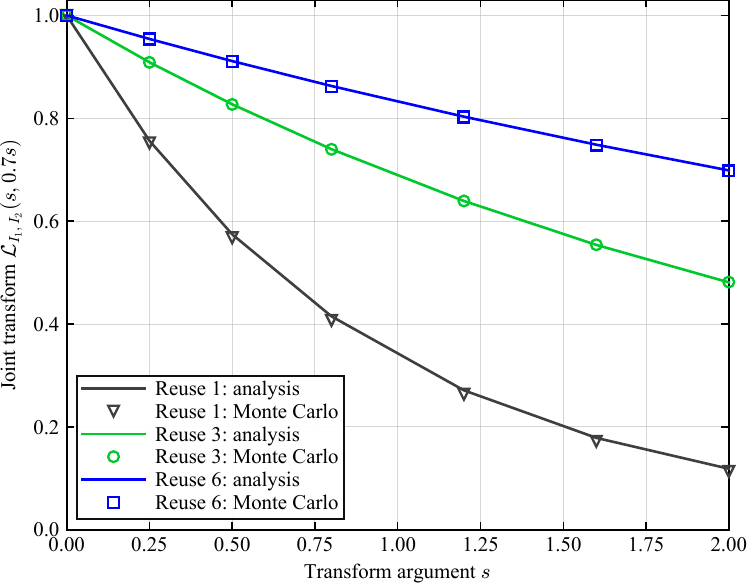}
\caption{Comparison of the analytical joint interference transform with MC simulation for three reuse factors.}
\label{fig:joint-transform-validation}
\end{figure}

Fig.~\ref{fig:joint-transform-validation} compares the joint transform with MC simulation under three reuse factors. The maximum absolute error remains below $0.01$ for both the transform and coverage, supporting the distributional model for simultaneous link success. As $K$ increases, the cochannel probability falls to $1/K$, so the transform decays more slowly and access coverage rises. Interference across scheduled resource blocks remains dependent because every branch of an external cluster shares one reuse state. Independent states would omit the covariance in Proposition~\ref{prop:load-marked-interference-moments}. The figure therefore isolates the interference benefit of increasing $K$. Later rate results include the bandwidth reduction $\Bcl=\Btot/K$, which can reverse this coverage ordering.

\begin{figure}[!ht]
\centering
\includegraphics[width=0.9\linewidth]{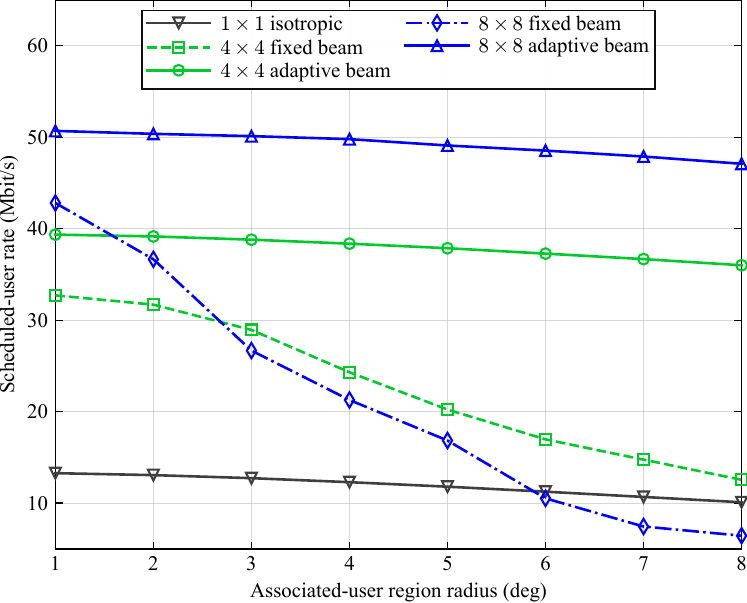}
\caption{Effect of the associated-user region radius on the mean scheduled-user rate.}
\label{fig:adaptive-fixed-beam}
\end{figure}

Fig.~\ref{fig:adaptive-fixed-beam} shows the mean scheduled-user rate as the associated-user region widens. Near the beam center, both fixed arrays outperform the isotropic reference and the $8\times8$ array gives the highest rate. Over a wider region, its narrow main lobe causes faster off-axis loss and the fixed-beam rate eventually falls below the isotropic result. At a radius of $8^\circ$, adaptive steering raises the $8\times8$ rate by a factor of about $7.3$. The adaptive curves decline gradually because each beam follows its scheduled UE. A larger array therefore benefits dispersed users only when its direction is adapted to the scheduled user. This effect is particularly relevant to LEO access because orbital motion continuously changes the angular relationship between a satellite and its associated UEs. As the array aperture increases, the higher directional gain is accompanied by greater sensitivity to angular mismatch, making adaptive steering increasingly important for converting array gain into a persistent service-rate gain. Increasing the array size and improving the steering capability should be considered jointly.

\subsection{Effect of User Load and Algorithm Convergence}
\begin{figure}[!ht]
\centering
\includegraphics[width=0.9\linewidth]{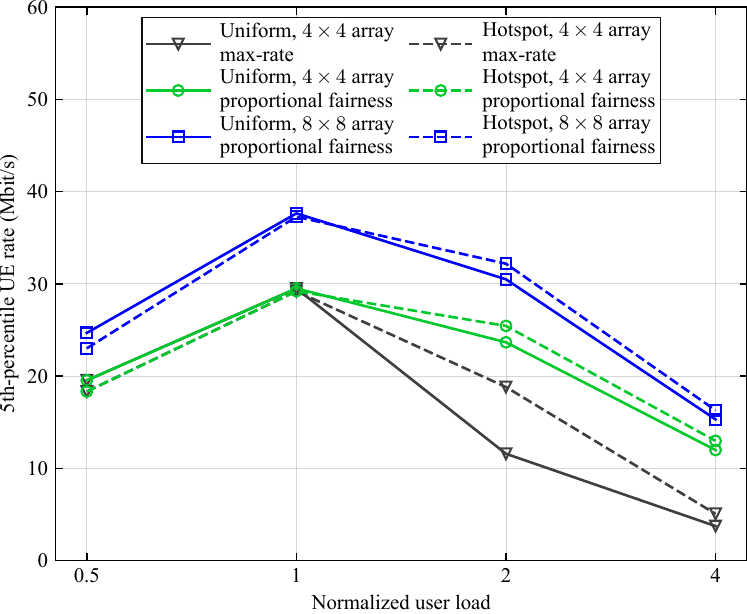}
\caption{Effect of normalized user load on the fifth-percentile long-term UE rate under max-rate and proportional-fair scheduling.}
\label{fig:load-fairness}
\end{figure}

Fig.~\ref{fig:load-fairness} shows how normalized load affects the fifth-percentile long-term UE rate. For $\rho<1$, additional users occupy idle branches and the rate peaks near one user per branch. For $\rho>1$, contention and time sharing reduce long-term rates. PF and max-rate scheduling are therefore similar at light load and separate as contention grows. At $\rho=4$, PF more than triples the fifth-percentile rate of the $4\times4$ uniform-user case while reducing the mean by only about $3\%$. It redistributes service toward users with low historical rates under nearly unchanged physical-layer capacity. The same ordering appears for uniform and hotspot users. A larger adaptive array raises the lower tail, while PF remains necessary under congestion. The peak around $\rho=1$ marks a transition in the dominant system bottleneck. Below this point, performance is mainly limited by branch utilization; above this point, the fixed number of simultaneous service opportunities causes persistent competition among associated UEs. Proportional-fair scheduling is most valuable after the system enters the distribution of available service opportunities among competing users.

\begin{figure}[!ht]
\centering
\includegraphics[width=0.9\linewidth]{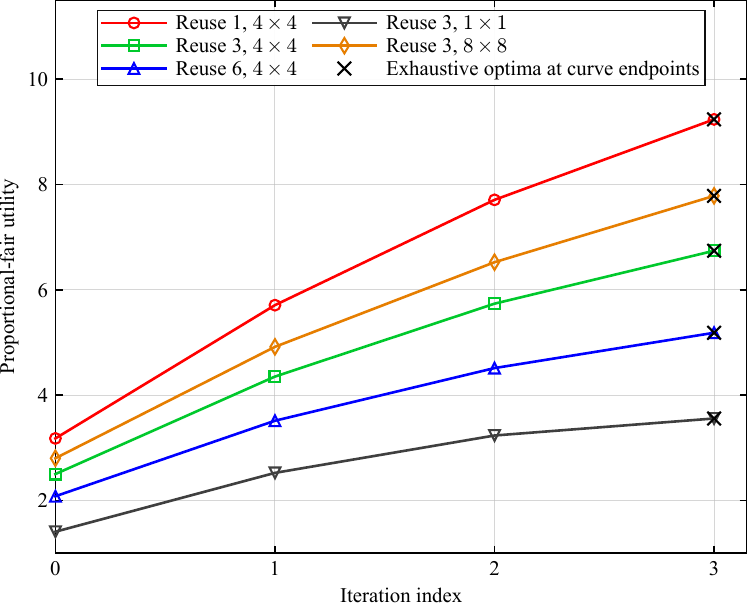}
\caption{Convergence of Algorithm~\ref{alg:multiuser-allocation} and comparison with exhaustive search.}
\label{fig:algorithm-convergence}
\end{figure}

Fig.~\ref{fig:algorithm-convergence} traces the PF utility from the leader-only initialization. Each accepted follower adjustment repeats matching and continuous allocation, so utility increases monotonically. The first additions give the largest gains by opening parallel service branches, while later gains diminish as more branches share the fixed budget. All curves settle after three adjustments and coincide with the exhaustive-search optima in the plotted small cases. The largest KKT residual is below $10^{-6}$. For the $4\times4$ array, utility decreases with $K$ because bandwidth loss exceeds the interference benefit. At $K=3$, a larger array raises utility through stronger user-directed beams. Follower activation is governed by a balance between spatial-service concurrency and per-branch resource availability.

\subsection{Effect of Follower Population and Orbital Geometry}
\begin{figure}[!ht]
\centering
\includegraphics[width=0.9\linewidth]{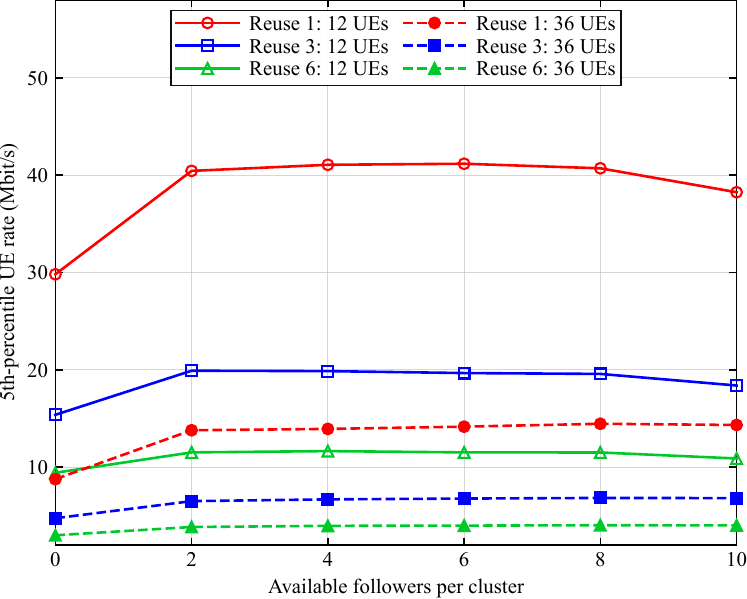}
\caption{Fifth-percentile UE rate versus follower population with equal per-branch bandwidth and power.}
\label{fig:follower-reuse}
\end{figure}

Fig.~\ref{fig:follower-reuse} divides bandwidth and power equally among a varying number of branches, isolating follower population from the optimized allocation in Fig.~\ref{fig:algorithm-convergence}. The first followers raise the fifth-percentile rate through parallel service. Their relative gain over the leader-only case is larger with 36 UEs for every $K$, because heavy load keeps more branches occupied. With 12 UEs, the rate reaches an interior maximum and then declines as concurrency saturates and each branch receives fewer resources. With 36 UEs, more followers remain useful until resource sharing and LF forwarding limit the gain. Equal sharing among all followers is therefore inefficient under light load. The $K=1$ curves remain highest. Together with Fig.~\ref{fig:joint-transform-validation}, this shows that improved interference coverage at larger $K$ does not guarantee a higher rate after bandwidth division.

\begin{figure}[!ht]
\centering
\includegraphics[width=0.9\linewidth]{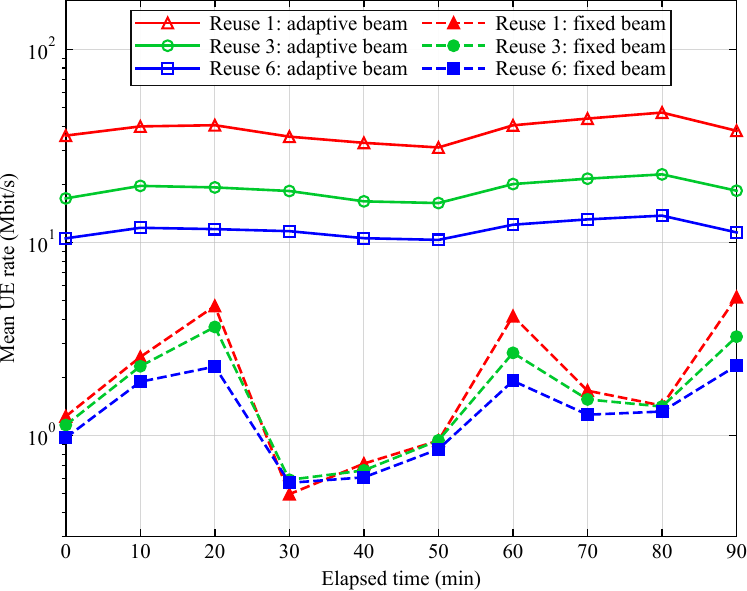}
\caption{Mean UE rate during orbital propagation with fixed ground-user locations and adaptive or fixed beams.}
\label{fig:tle-multiuser}
\end{figure}

We next propagate public TLE data at ten-minute intervals with the Simplified General Perturbations 4 (SGP4) model \cite{acciarini2025dsgp4}. The 100 fixed ground users update their strongest-visible-cluster associations as the satellites move. Adaptive steering gives a higher mean rate at every time and for every $K$ in Fig.~\ref{fig:tle-multiuser}. Its average rate is more than eight times the fixed-beam rate for each reuse factor. Fixed beams vary more sharply because orbital motion changes pointing offset together with distance, visibility, and cluster load. The $K=1$ curves remain highest because their bandwidth advantage exceeds the interference reduction at larger $K$. This result extends the BPP design trends to a changing visible topology, which connects the stochastic-geometry results with the time-varying operating conditions of an actual LEO constellation.

\section{Further Discussion}
\subsection{Orbital Geometry and User Association}
The spherical BPP characterizes average behavior over random cluster locations and supports network-level analysis of reuse and interference correlation. Orbital propagation resolves how visibility and strongest-RSRP association change with time. The resulting changes in link distance, cluster load, and cochannel interferers are consistent with dense-LEO coexistence analysis \cite{kim2025coexistence}. Their common design trends connect deployment-level averages with resource and beam decisions along changing trajectories.

\subsection{Design Implications}
Beam steering, scheduling, and follower activation address different bottlenecks. Steering controls spatial gain, PF scheduling distributes opportunities among competing users, and activation controls service concurrency. They should be coordinated through the associated load because array size does not address unfair time sharing and additional followers do not correct off-axis loss.
The reuse factor acts on a network-planning scale. Increasing $K$ reduces cochannel activity and cluster bandwidth at the same time, so it should be selected through the user-rate objective. Fig.~\ref{fig:follower-reuse} further shows that light loads favor a moderate follower population, whereas heavy loads can use more branches. The cluster-total budget makes this cost of parallel service explicit.



\section{Conclusion}
This paper studied multiuser downlink service in follower-based LEO clusters with fixed bandwidth and power. The derived joint interference transform preserves the common reuse state of each external cluster and gives simultaneous end-to-end coverage and long-term rate with follower forwarding.
We formulated a PF allocation problem with a coverage requirement for every scheduled user. Hungarian matching assigns users to active branches, a convex subproblem allocates resources under sampled channel uncertainty, and add/drop moves adapt follower activity to load. Each accepted update increases utility. The continuous allocation satisfies the KKT conditions for its assignment, and the algorithm reaches the exhaustive-search optimum in all tested small cases.

Adaptive steering preserves large-array gain over a wide user region. Under high load, PF more than triples the fifth-percentile rate with little change in mean rate. Equal-share results show that light loads favor a moderate follower population, while heavy loads use more branches effectively. Larger $K$ improves interference coverage, although its bandwidth loss reduces utility and rate in the studied settings. Orbital propagation confirms the steering advantage as visibility and association change. Therefore, follower activity is a load-dependent resource decision coupled to beam alignment and frequency planning. This make the application of follower-based cluster be more complete in practice.

\appendices
\section{Proof of Theorem~\ref{thm:joint-interference-lt}}\label{app:joint-lt}
Condition on $\mathcal C_0$ and consider one external cluster with parent position $\bm X=\bm x$. For fixed follower offsets $(\bm\psi,\bm\phi)$, scheduling state $\sigma$, and matching color $Q=1$, the contribution to component $q$ is $Y_q=\ell_q^{\mathrm I}W_q$. Let $\bm Y=(Y_1,\ldots,Y_{N_{\mathrm I}})^{\mathsf T}$ collect these color-matching contributions. The SR fading powers are conditionally independent across the tagged links, and therefore
\begin{equation}
\scalebox{0.87}{$\displaystyle
\E\!\left[\exp\!\left(-\sum_{q=1}^{N_{\mathrm I}}s_qY_q\right)\middle|\bm x,\bm\psi,\bm\phi,\sigma,Q=1,\mathcal C_0\right]
=\prod_{q=1}^{N_{\mathrm I}}\mathcal M_W(s_q\ell_q^{\mathrm I}).
$}
\label{eq:app-state-conditioned-transform}
\end{equation}
Here, each $\ell_q^{\mathrm I}$ is evaluated at $(\bm x,\bm\psi,\bm\phi,\sigma)$ according to \eqref{eq:conditional-interference-coefficient}. Averaging \eqref{eq:app-state-conditioned-transform} over the scheduling probabilities in \eqref{eq:scheduling-state-probability} and the follower measure in \eqref{eq:joint-follower-offset-measure} gives
\begin{equation}
\E\!\left[e^{-\bm s^{\mathsf T}\bm Y}\middle|\bm X=\bm x,Q=1,\mathcal C_0\right]=\Upsilon(\bm s\mid\bm x,\mathcal C_0).
\label{eq:app-matching-color-transform}
\end{equation}
If $Q=0$, every component contributed by this cluster is zero. Since $Q$ is Bernoulli with mean $1/K$, averaging the common color once yields
\begin{equation}
\begin{split}
&\E\!\left[e^{-Q\bm s^{\mathsf T}\bm Y}\middle|\bm X=\bm x,\mathcal C_0\right]\\
&\quad=1-\frac1K+\frac1K\Upsilon(\bm s\mid\bm x,\mathcal C_0)
=\mathcal G(\bm s,\bm x\mid\mathcal C_0).
\end{split}
\label{eq:app-color-averaged-kernel}
\end{equation}
This step preserves the dependence generated by the common user set, schedule, follower geometry, and reuse color. Averaging the parent position gives the transform of one generic external cluster,
\begin{equation}
\mathcal L_1(\bm s\mid\mathcal C_0)=\int_{\mathbb S_{R_{\mathrm S}}^2}\mathcal G(\bm s,\bm x\mid\mathcal C_0)f_{\bm X\mid\mathcal C_0}(\bm x\mid\mathcal C_0)\,\dd\bm x,
\label{eq:app-parent-averaged-transform}
\end{equation}
where $\mathcal L_1$ denotes the transform of one external cluster. Finally, write $\Ivec=\sum_{j=1}^{\NL-1}Q_j\bm Y_j$. Conditional independence across external clusters gives
\begin{equation}
\Lcal_{\Ivec}(\bm s\mid\mathcal C_0)=\prod_{j=1}^{\NL-1}\E\!\left[e^{-Q_j\bm s^{\mathsf T}\bm Y_j}\middle|\mathcal C_0\right]=[\mathcal L_1(\bm s\mid\mathcal C_0)]^{\NL-1}.
\label{eq:app-external-cluster-product}
\end{equation}
Substitution of \eqref{eq:app-parent-averaged-transform} into \eqref{eq:app-external-cluster-product} proves \eqref{eq:multiuser-joint-interference-lt}.

\section{Proof of Proposition~\ref{prop:load-marked-interference-moments}}\label{app:load-marked-moments}
Let $\bm Y_j$ be the color-matching contribution of external cluster $j$ after averaging its parent and noncolor marks as in \eqref{eq:parent-averaged-cluster-transform}. Differentiating a multivariate Laplace transform at the origin gives
\begin{equation}
\begin{aligned}
\E[Y_{j,q}\mid\mathcal C_0]
&=-\left.\frac{\partial\overline\Upsilon}{\partial s_q}\right|_{\bm s=\bm0}=m_q,\\
\E[Y_{j,q}Y_{j,\ell}\mid\mathcal C_0]
&=\left.\frac{\partial^2\overline\Upsilon}{\partial s_q\partial s_\ell}\right|_{\bm s=\bm0}=m_{q\ell}.
\end{aligned}
\label{eq:app-load-marked-raw-moments}
\end{equation}
For the common color mark, $Q_j^2=Q_j$ and $\E[Q_j]=1/K$. Hence, the one-cluster colored moments are
\begin{equation}
\E[Q_jY_{j,q}\mid\mathcal C_0]=\frac{m_q}{K},\qquad \E[Q_jY_{j,q}Q_jY_{j,\ell}\mid\mathcal C_0]=\frac{m_{q\ell}}{K}.
\label{eq:app-common-color-moments}
\end{equation}
Because $I_q=\sum_{j=1}^{\NL-1}Q_jY_{j,q}$ and the colored vectors are conditionally independent across $j$, summing \eqref{eq:app-common-color-moments} gives \eqref{eq:load-marked-interference-mean}. Cross terms with two different clusters cancel when the product of means is subtracted, leaving
\begin{equation}
\begin{split}
&\operatorname{Cov}(I_q,I_\ell\mid\mathcal C_0)\\
&\quad=(\NL-1)\bigl\{\E[QY_qQY_\ell\mid\mathcal C_0]
-\E[QY_q\mid\mathcal C_0]\E[QY_\ell\mid\mathcal C_0]\bigr\}.
\end{split}
\label{eq:app-aggregate-covariance-sum}
\end{equation}
where $Q$ and $\bm Y=(Y_1,\ldots,Y_{N_{\mathrm I}})^{\mathsf T}$ denote the reuse mark and color-matching contribution vector of a generic external cluster. Equation~\eqref{eq:app-aggregate-covariance-sum} becomes \eqref{eq:load-marked-interference-covariance} after using \eqref{eq:app-common-color-moments}. Under independent colors $Q_{j,q}$ and $Q_{j,\ell}$ for $q\ne\ell$, $\E[Q_{j,q}Q_{j,\ell}]=1/K^2$, which gives \eqref{eq:independent-color-covariance}. Subtracting that expression from \eqref{eq:load-marked-interference-covariance} proves \eqref{eq:shared-color-covariance-gap}; its right-hand side is nonnegative because $Y_qY_\ell\geq0$.

\section{Proof of Theorem~\ref{thm:scheduled-coverage-rate}}\label{app:scheduled-coverage-rate}
Let $\overline F_W(w)=1-F_W(w)$ be the complementary CDF of the SR power. Equations~\eqref{eq:sr-cdf} and \eqref{eq:sr-mixture-weight} give
\begin{equation}
\overline F_W(w)=\sum_{\kappa=0}^{\infty}\omega_\kappa\exp\!\left(-\frac{w}{2b_{\mathrm s}}\right)\sum_{n=0}^{\kappa}\frac{(w/(2b_{\mathrm s}))^n}{n!}.
\label{eq:app-sr-ccdf}
\end{equation}
For each $q\in\mathcal K$, write $\Gamma_q^{\mathrm A}=\Gamma_{u_q,r_q}^{\mathrm A}$, let $Z_q=b_qN_{0,\mathrm U}+I_q$, and abbreviate $a_q=a_q(\gamma_q)$. The access event can be written as
\begin{equation}
\Gamma_q^{\mathrm A}>\gamma_q\quad\Longleftrightarrow\quad W_q>2b_{\mathrm s}a_q(\gamma_q)Z_q,
\label{eq:app-scheduled-threshold}
\end{equation}
where $a_q(\gamma_q)$ is defined in \eqref{eq:scheduled-lt-argument}. Conditional on $\bm Z_{\mathcal K}=(Z_q:q\in\mathcal K)$, the desired fading powers are independent. Substituting \eqref{eq:app-scheduled-threshold} into \eqref{eq:app-sr-ccdf} therefore yields
\begin{equation}
\begin{split}
&\Pr\!\left(\bigcap_{q\in\mathcal K}\{\Gamma_q^{\mathrm A}>\gamma_q\}\middle|\bm Z_{\mathcal K}\right)\\
&\quad=\prod_{q\in\mathcal K}\left[\sum_{\kappa_q=0}^{\infty}\omega_{\kappa_q}e^{-a_qZ_q}\sum_{n_q=0}^{\kappa_q}\frac{(a_qZ_q)^{n_q}}{n_q!}\right].
\end{split}
\label{eq:app-conditioned-joint-success}
\end{equation}
Expanding the finite polynomial sums for fixed $\bm\kappa$ and then averaging over $\bm Z_{\mathcal K}$ gives
\begin{equation}
\begin{split}
P_{\mathcal K}^{\mathrm A}
&=\sum_{\bm\kappa}\left(\prod_{q\in\mathcal K}\omega_{\kappa_q}\right)
\sum_{\bm0\preceq\bm n\preceq\bm\kappa}\left(\prod_{q\in\mathcal K}\frac{a_q^{n_q}}{n_q!}\right)\\[-1mm]
&\quad\times\E\!\left[\prod_{q\in\mathcal K}Z_q^{n_q}e^{-\sum_{q\in\mathcal K}a_qZ_q}\right].
\end{split}
\label{eq:app-expanded-joint-success}
\end{equation}
The joint Laplace transform of $\bm Z_{\mathcal K}$ is $\mathcal H_{\mathcal K}$ in \eqref{eq:noise-weighted-joint-transform}. For any nonnegative integer vector $\bm n$,
\begin{equation}
\begin{split}
&\E\!\left[\prod_{q\in\mathcal K}Z_q^{n_q}e^{-\sum_{q\in\mathcal K}s_qZ_q}\right]\\
&\quad=(-1)^{\sum_{q\in\mathcal K}n_q}\left[\prod_{q\in\mathcal K}\frac{\partial^{n_q}}{\partial s_q^{n_q}}\right]
\mathcal H_{\mathcal K}(\bm s\mid\mathcal C_0).
\end{split}
\label{eq:app-mixed-lt-derivative}
\end{equation}
Evaluating \eqref{eq:app-mixed-lt-derivative} at $s_q=a_q$ and inserting it into \eqref{eq:app-expanded-joint-success} produces \eqref{eq:mixed-coverage-derivative} and proves \eqref{eq:joint-scheduled-access-coverage}. For a follower component, end-to-end success is the intersection of its access event and its independent LF event. Distinct scheduled follower branches have independent LF fading under the theorem assumptions, so multiplication by their LF success probabilities proves \eqref{eq:joint-scheduled-e2e-coverage}.

Let $\Omega_{\kappa_{\max}}=\sum_{\kappa=0}^{\kappa_{\max}}\omega_{\kappa}$ be the retained SR mixture mass for one desired link. The retained joint mass is $\Omega_{\kappa_{\max}}^{|\mathcal K|}$, while every conditional success probability multiplying an omitted mixture term lies in $[0,1]$. The total omitted contribution is therefore at most $1-\Omega_{\kappa_{\max}}^{|\mathcal K|}$, which proves \eqref{eq:joint-coverage-truncation-bound}.

\section{Proof of Theorem~\ref{thm:scheduled-long-term-rate}}\label{app:scheduled-long-term-rate}
For any nonnegative random variable $X$, Tonelli's theorem gives the layer-cake identity
\begin{equation}
\E[X]=\int_0^{\infty}\Pr(X>y)\,\dd y,
\label{eq:app-layer-cake}
\end{equation}
where $y\geq0$ is the integration variable.
Condition on $x_{0,u,r}=1$ and $\mathcal C_0$. For a leader branch, inversion of the access-rate expression in \eqref{eq:scheduled-access-link} gives
\begin{equation}
\{C_{u,\mathrm L}^{\mathrm E}>y\}=\{\Gamma_{u,\mathrm L}^{\mathrm A}>\eta_{u,\mathrm L}^{\mathrm A}(y)\}.
\label{eq:app-leader-rate-event}
\end{equation}
For follower branch $r=(\mathrm F,i)$, Definition~\ref{def:scheduled-e2e-service} and the threshold maps in \eqref{eq:scheduled-rate-threshold-maps} give
\begin{equation}
\{C_{u,r}^{\mathrm E}>y\}=\{\Gamma_{u,r}^{\mathrm A}>\eta_{u,r}^{\mathrm A}(y)\}\cap\{\Gamma_{\mathrm{LF},i}>\eta_i^{\mathrm{LF}}(y)\}.
\label{eq:app-follower-rate-event}
\end{equation}
The access and LF events in \eqref{eq:app-follower-rate-event} are independent under the model assumptions. Consequently, the probabilities of \eqref{eq:app-leader-rate-event} and \eqref{eq:app-follower-rate-event} are exactly the two branches of $T_{u,r}^{\mathrm E}(y)$ in \eqref{eq:scheduled-rate-survival}. Applying \eqref{eq:app-layer-cake} proves \eqref{eq:mean-scheduled-branch-rate}.

The time-average rate delivered to UE $u$ over $T$ slots is
\begin{equation}
\overline R_u^{(T)}=\frac1T\sum_{t=1}^{T}\sum_{r\in\Rset_0}x_{0,u,r}(t)C_{u,r}^{\mathrm E}(t).
\label{eq:app-user-time-average}
\end{equation}
Stationarity and ergodicity imply that each summand converges to its expectation. Since $\pi_{u,r}=\Pr\{x_{0,u,r}(t)=1\}$ and $\overline C_{u,r}^{\mathrm E}$ is the conditional mean given that event, $\lim_{T\to\infty}\overline R_u^{(T)}=\sum_r\pi_{u,r}\overline C_{u,r}^{\mathrm E}$ almost surely. This proves \eqref{eq:stationary-user-rate}.

\section{Proof of Theorem~\ref{thm:algorithm-properties}}\label{app:algorithm-properties}
Fix the common sample set. If exactly $a$ followers are active, there are $\binom{\NF}{a}$ active sets and $1+a$ available branches. Assigning exactly $k$ of these branches requires choosing the branches and then selecting an ordered $k$-tuple of distinct UEs. The corresponding count is
\begin{equation}
\binom{1+a}{k}(\NU)_k=\binom{1+a}{k}\frac{\NU!}{(\NU-k)!},
\label{eq:app-partial-injective-assignment-count}
\end{equation}
where $(\NU)_k$ is the falling factorial. Summing \eqref{eq:app-partial-injective-assignment-count} over admissible $k$ and $a$ proves the finite bound \eqref{eq:finite-discrete-state-bound}.

Every accepted transition satisfies \eqref{eq:monotone-acceptance-rule}. Hence, after $T$ accepted transitions,
\begin{equation}
\Phi(\chi^{(T)})-\Phi(\chi^{(0)})>\delta\sum_{t=0}^{T-1}\max\{1,|\Phi(\chi^{(t)})|\}>0.
\label{eq:app-strict-objective-increase}
\end{equation}
An accepted state cannot therefore equal any earlier accepted state. Since $\mathfrak X$ is finite, the uncapped sequence has at most $|\mathfrak X|-1$ accepted transitions. The explicit cap additionally limits the number of outer iterations to $T_{\max}$.

If the algorithm stops because no candidate passes \eqref{eq:monotone-acceptance-rule}, every $\chi'\in\mathcal N_{\mathrm{ex}}(\chi)$ satisfies \eqref{eq:exchange-stability-condition}; otherwise that candidate would be accepted. The same argument applies to every tested single-follower add/drop state. This establishes the stated local stability. For the final fixed assignment, Lemma~\ref{lem:fixed-assignment-convexity} gives the KKT characterization of \eqref{eq:fixed-assignment-problem} whenever Slater's condition holds.

One Hungarian assignment costs $\mathcal O(n_{\mathrm a}^3)$ \cite{kuhn1955hungarian}. One exchange round tests at most $R_{\mathrm a}(R_{\mathrm a}-1)/2$ pairwise swaps and $R_{\mathrm a}(\NU-R_{\mathrm a})_+$ scheduled/unscheduled replacements. Including the incumbent solve and at most $T_{\mathrm e}$ exchange rounds gives the multiplier $E$. Each outer iteration evaluates the incumbent active set and at most $\NF$ single-follower toggles, and there are at most $T_{\max}$ iterations. Multiplying these factors proves \eqref{eq:algorithm-complexity}.

\bibliographystyle{IEEEtran}
\bibliography{manuscript_references}

\begin{IEEEbiography}[{\includegraphics[width=1in,height=1.25in,clip,keepaspectratio]{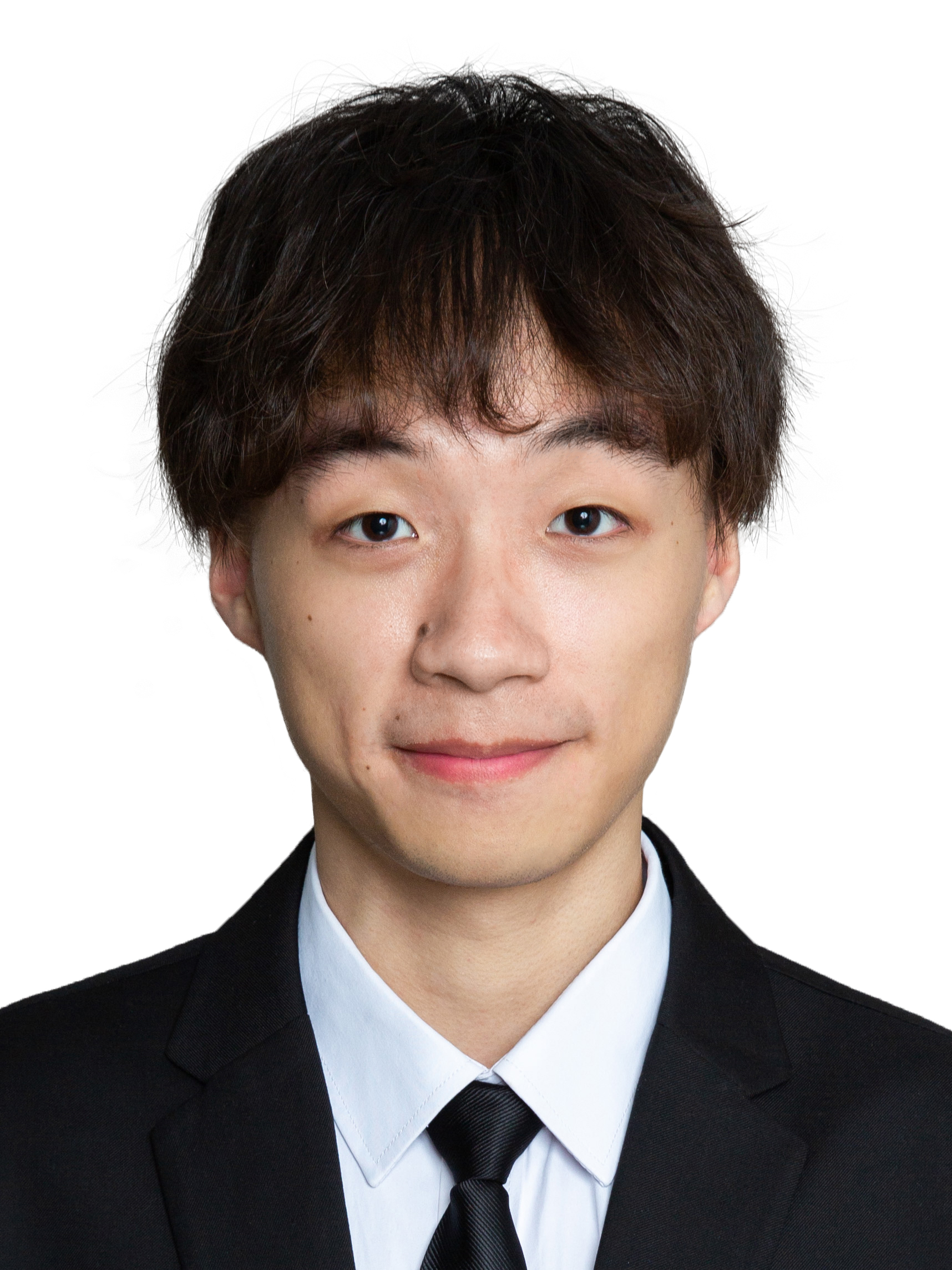}}]{Rundong Li} received the B.S. degree in Communication Engineering from Changsha University, Changsha, China, in 2025. He is currently pursuing the M.S. degree in Electronic and Information Engineering at the same university. His current research interests include positioning and attitude measurement algorithms, as well as artificial intelligence applications in satellite navigation.
\end{IEEEbiography}

\begin{IEEEbiography}[{\includegraphics[width=1in,height=1.25in,clip,keepaspectratio]{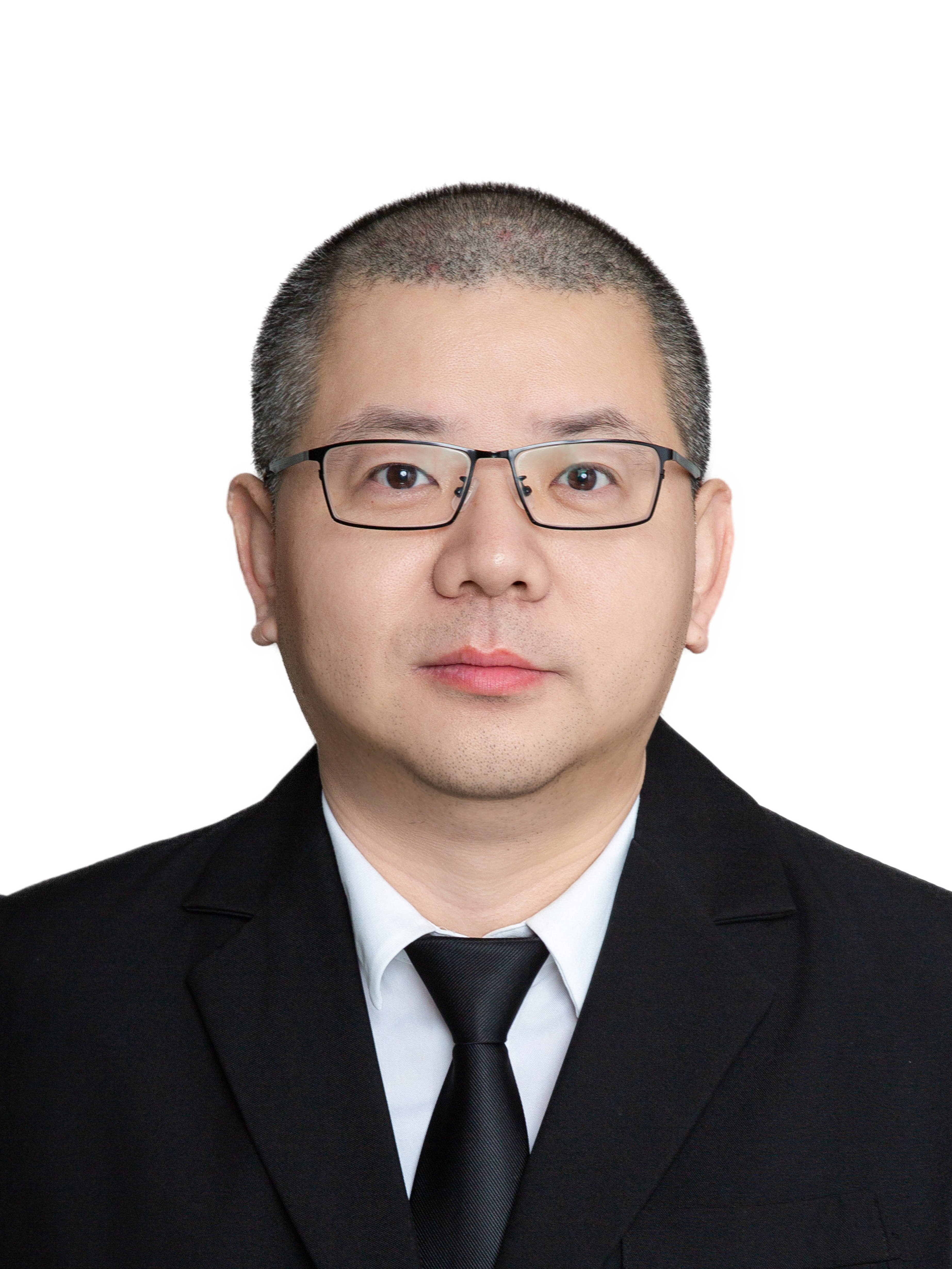}}]{Peng Wu} received the Ph.D. degree in Information and Communication Engineering from National University of Defense Technology, Changsha, China in 2014. He is currently an Associate Professor of School of Electronic Information and Electrical Engineering, Changsha University, Changsha, China. His research interests include satellite navigation application technology and high-precision positioning technology. Dr. Wu serves as a reviewer for many international journals including IEEE Access, GPS Solutions, and so on.
\end{IEEEbiography}

\begin{IEEEbiography}[{\includegraphics[width=1in,height=1.25in,clip,keepaspectratio]{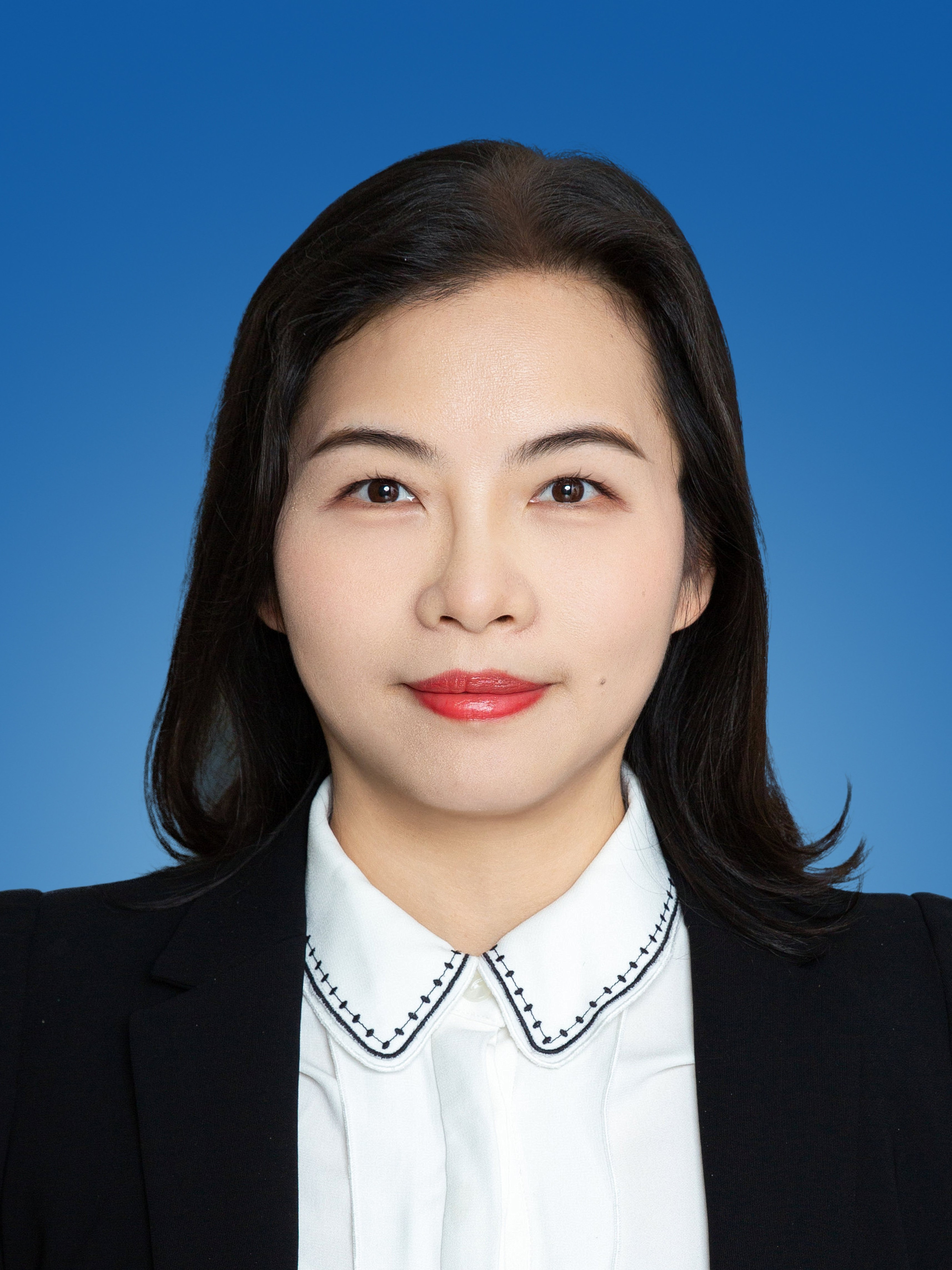}}]{Lu Feng} received her Ph.D.degree at the National University of Defense Technology, Changsha, China in 2025. She is currently an associate professor at the School of Electronic Communication and Electrical Engineering, Changsha University. Her main research interest is satellite navigation application technology.
\end{IEEEbiography}

\begin{IEEEbiography}
[{\includegraphics[width=1in,height=1.25in,clip,keepaspectratio]{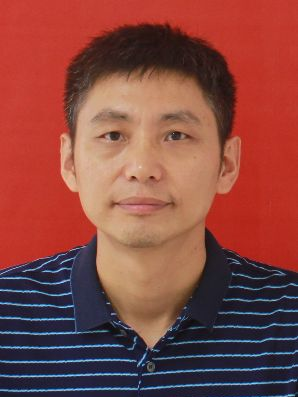}}]{Peidong Zhu} (Senior Member, IEEE) received the Ph.D. degree in Computer Science from National University of Defense Technology (NUDT), Changsha, Hunan, China in 1999. He was a professor with College of Computer of NUDT until 2017. Currently, he works in School of Electronic Information and Electrical Engineering of Changsha University. His research interests include safety and security control of cyber-physical system and smart vehicles. He is a senior member of IEEE (SM'11).
\end{IEEEbiography}
\vfill
\end{document}